\documentclass{article}
\PassOptionsToPackage{table}{xcolor}
\usepackage{iclr2026_conference,times}
\usepackage{amsmath,amssymb,booktabs,graphicx,array,tabularx,multirow,placeins,enumitem}
\usepackage[skip=4pt]{caption}
\setlist{itemsep=1.5pt,parsep=0pt,topsep=2.5pt,leftmargin=1.5em}
\usepackage{xcolor}
\usepackage{iftex}
\ifPDFTeX\usepackage[utf8]{inputenc}\fi
\ifXeTeX
  \usepackage{xeCJK}
  \setCJKmonofont{FandolSong-Regular.otf}
  \newCJKfontfamily\jpfont{HaranoAjiMincho-Regular.otf}
  \newcommand{\cjk}[1]{#1}
  \newcommand{\jp}[1]{{\jpfont #1}}
\else
  \usepackage{CJKutf8}
  \newcommand{\cjk}[1]{\begin{CJK}{UTF8}{gbsn}#1\end{CJK}}
  \newcommand{\jp}[1]{\begin{CJK}{UTF8}{min}#1\end{CJK}}
\fi
\usepackage{url}
\usepackage[hidelinks]{hyperref}

\iclrfinalcopy
\newcommand{\project}{Project Alicization}
\newcommand{\alice}{ALICE}
\newcommand{\alicetts}{ALICE TTS}
\newcommand{\alicemem}{ALICE Memory}
\newcommand{\selfrun}{\textsuperscript{\scalebox{0.5}{\normalsize$\blacklozenge$}}}
\DeclareMathSizes{6.4}{6}{5}{5}
\DeclareMathSizes{6.6}{7}{5}{5}
\newcolumntype{Y}{>{\raggedright\arraybackslash}X}
\definecolor{rowhl}{HTML}{EEF4FB}
\definecolor{panelbg}{HTML}{E9F0F7}
\definecolor{linkblue}{HTML}{1B2A7A}

\title{Project Alicization Technical Report\texorpdfstring{\\ {\large Building ALICE, a Modular Full-Duplex AI Companion\\ with Long-Term Memory and Expressive Speech}}{: Building ALICE, a Modular Full-Duplex AI Companion with Long-Term Memory and Expressive Speech}}
\author{Project Alicization Team \\[4pt]
  \normalfont\raisebox{-0.18em}{\includegraphics[height=1.05em]{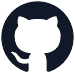}}\hspace{0.45em}\href{https://github.com/kkcc-1/Alicization}{\textcolor{linkblue}{\texttt{https://github.com/kkcc-1/Alicization}}} \\[2pt]
  \normalfont\raisebox{-0.18em}{\includegraphics[height=1.05em]{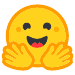}}\hspace{0.45em}\href{https://huggingface.co/kkcc-x/Alice-Live}{\textcolor{linkblue}{\texttt{https://huggingface.co/kkcc-x/Alice-Live}}}}

\begin{document}
\maketitle
\lhead{Project Alicization Technical Report}
\rhead{December 2026}

\begin{abstract}
\setlength{\parskip}{3pt}
Full-duplex voice agents need sub-second interruption handling alongside multi-second reasoning and tool use. \textbf{\project{}} implements \alice{}, a modular voice runtime that drafts speech speculatively, holds external writes until the user yields the floor, and delegates longer jobs to Claude Code or Codex over the Agent Client Protocol (ACP).

On Full-Duplex-Bench (FDB~v1--v3), \mbox{\alice{}-Live} achieves the highest reported scores on interruption response (90.5\%), disfluent tool pass@1 (72.0\%), and live dialogue (4.212/5, official Gemini-2.5-Flash judge), with 0.589\,s p50 first audio on answered turns. With thinking on, it scores 96.4\% on Big-Bench Audio. Swapping in the DeepSeek API for one submitted trial averages 83.4\% across domains on all 278 \mbox{$\tau$-Voice~v1} tasks. Offline, adding a Qwen3-Omni-30B-A3B-Instruct branch (\mbox{\alice{}-Omni}) averages 74.3\% across MMAU, MMAR, and MMSU and reaches 52.2\% on \mbox{AudioMC}.

\alicemem{} Fast runs on CPU with zero online LLM calls (26.5\,ms p50), reaching 77.08\% on LoCoMo10 with GPT-4o-mini and 81.23\% with \mbox{GPT-4.1-mini}. In live trials, \alice{} passes all 40 proactive cases compared with 45.0\% for a matched ablation. \alicetts{} raises trilingual \texttt{emotion2vec+} accuracy from 5.0--17.9\% to \mbox{68.1--82.1\%} and lifts Chinese and English CV3-Eval Omni emotion accuracy by 12.7 and 8.7\,pp, keeping untagged cloning similarity within 0.005 of stock. The Apache-2.0 runtime is on \href{https://github.com/kkcc-1/Alicization}{GitHub} and non-commercial speech weights are on \href{https://huggingface.co/kkcc-x/Alice-Live}{Hugging Face}.

\end{abstract}

\section{Introduction}\label{sec:intro}

During a brief pause, a voice assistant may already have transcribed the request, drafted a reply, and staged a calendar write. If the speaker continues, \emph{``Remind me at six \ldots{} actually, make it seven,''} committing on the first pause produces the wrong action. Supporting mid-turn revisions without introducing dead air means starting preparation early while holding commitment until the turn closes.

Overlapping speech poses a related floor-control problem while the assistant is talking or running background tasks. Incoming audio can be a short backchannel (``mm-hmm'') that should not interrupt playback, a correction that should stop it immediately, or nearby speech not addressed to the assistant. Over longer horizons, a personal companion also has to update preferences inside per-persona memory vaults and render controllable prosody in a stable voice.

Open-weight streaming speech models~\citep{freezeomni,kyutairl,nemotronvc,stepaudio2p5,mosslive,unistream}, cascaded duplex pipelines~\citep{duplexcascade}, and digital-human runtimes~\citep{mio} strike different balances between timing and reasoning. Compact end-to-end models start speaking quickly but tend to weaken on reasoning and tool use: Moshi and PersonaPlex begin smooth turns in 0.27\,s and 0.17\,s, respectively, yet score 4.4--19.1\% on Big-Bench Audio (BBA, Table~\ref{tab:main_results}; \citealp{moshi,personaplex,aas2s}). Naive cascades preserve language intelligence, but blocking tool calls stall playback, fixed silence timers cut off hesitations, and background voices trigger spurious turns.

\textbf{\project{}} separates speculative preparation from commitment. Concurrent systems also speak early and commit late~\citep{sophonv2} or offload slower tasks~\citep{realtimevenus,sageinteraction,higgsduplex,tmlinteraction}. In \alice{}, one epoch-indexed controller enforces the same boundary across playback, dialogue history, tool writes, and background coding agents, coordinating four components in parallel:

\begin{itemize}
\item \textbf{Full-duplex speech core (\S\ref{sec:arch_duplex}).} Causal turn detection, speculative drafting, and four-way overlap handling separate interruptions, backchannels, and asides, while client and server drop stale audio on turn changes.
\item \textbf{Spoken agent (\S\ref{sec:arch_agent}).} Turn-gated tools manage live actions alongside an optional cancellable reasoning solver, ACP offloads longer jobs to Claude Code or Codex, and an optional offline branch supplies acoustic evidence.
\item \textbf{Long-term memory and companionship (\S\ref{sec:arch_memory}).} \alicemem{} retrieves persona-scoped evidence on CPU under a 50\,ms budget, with offline verification, user-triggered retraction, and consent-gated check-ins.
\item \textbf{Expressive trilingual speech (\S\ref{sec:tts}).} \alicetts{} shares one synthesizer across Japanese, Chinese, and English, using switchable 336\,MB adapters for emotion, intensity, and vocal events without hurting untagged voice cloning.
\end{itemize}

\section{Cascaded Modular Architecture}\label{sec:arch}

\subsection{Why a Modular Cascade?}

The gap between a pause and a correction is often shorter than one LLM round-trip. We therefore connect the session controller directly to streaming audio so it can stop playback, hold a write, or pass a backchannel before generation finishes. Five constraints define the module boundaries:

\begin{itemize}
\item \textbf{Bounded live path.} Turn decisions rely strictly on causal audio received so far, and local retrieval runs under a fixed CPU budget so drafting starts early.
\item \textbf{Epoch cancellation.} A monotonic epoch tags each reply, its audio, and pending calls, letting a new user turn invalidate stale output on client and server.
\item \textbf{Gated slow work.} The in-turn solver cancels on barge-in, while longer background jobs return a receipt and report back once the floor clears.
\item \textbf{Scoped access.} Each user--persona pair has an isolated memory vault, and each desktop session exposes only the tool schemas declared by that client.
\item \textbf{Swappable modules.} One controller serves interchangeable dialogue models and audio workers, each with its own precision and device placement.
\end{itemize}

\textbf{\mbox{\alice{}-Live}} pairs Qwen3-ASR-1.7B~\citep{qwen3asr}, local \mbox{Qwen3.8-27B}~\citep{qwen38}, and \alicetts{} on Fish Audio S2-Pro~\citep{fishs2}, with optional hot-swap to the DeepSeek API. Turn detection uses VoxTurn~\citep{voxturn} with Smart~Turn~\citep{smartturn} as fallback. The controller exposes an unevaluated AudioLM slot, and \textbf{\mbox{\alice{}-Omni}} attaches a parallel Qwen3-Omni-30B-A3B-Instruct branch~\citep{qwen3omni} for offline acoustic perception.

\subsection{End-to-End Runtime Walkthrough}

\begin{figure}[!t]
\centering
\includegraphics[width=1.0\linewidth]{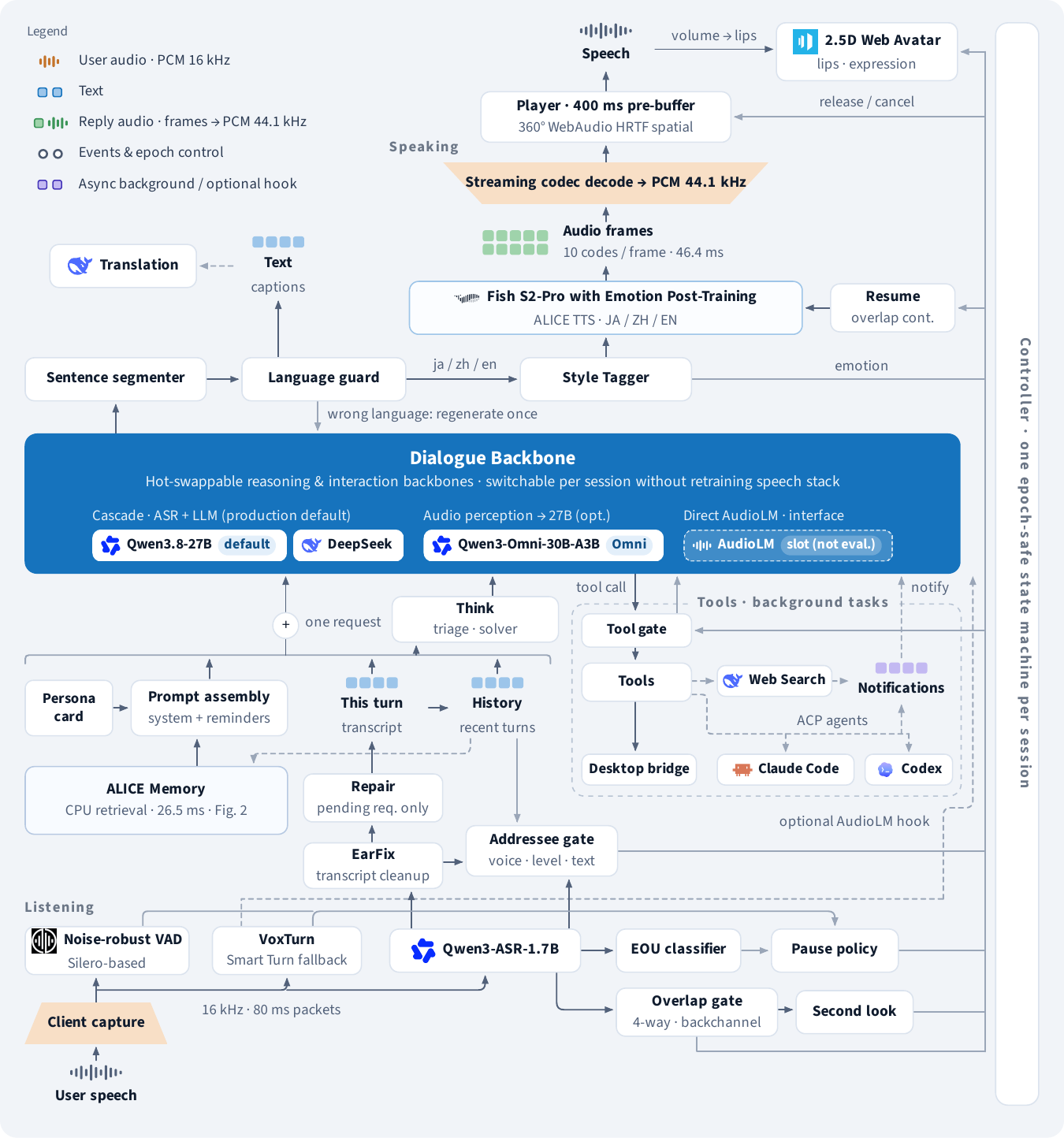}
\captionsetup{font={small,stretch=0.9},skip=2pt}
\caption{VAD, turn detection, and streaming ASR read the 16\,kHz audio stream in parallel while addressee and overlap gates drive floor control. The AudioLM slot is an unevaluated interface. Resume handles harmless overlaps; Think handles in-turn reasoning; Web Search, desktop tools, and ACP handoffs to Claude Code or Codex share the turn gate. Figure~\ref{fig:memory_companion} expands the memory path.}
\label{fig:system_architecture}
\end{figure}

Figure~\ref{fig:system_architecture} traces a spoken request through the runtime. The client streams 16\,kHz audio in 80\,ms packets so voice activity detection (VAD), turn detection, and streaming ASR run in parallel. EarFix can repair names in the pending transcript without altering the floor-control signal. On the first pause, the dialogue model drafts a reply from recent history, the transcript, and scoped memory.

The pause policy holds the first audio frame and any pending write. If the speaker adds ``actually, make it seven,'' the controller drops the draft for six. Once the corrected turn closes, the tool gate rechecks the request before dispatch so the model can speak the result in the same utterance. Between generation and synthesis, the Sentence segmenter splits clauses, the Language guard requests one regeneration on language drift, and optional Translation streams captions. The Style Tagger sets prosody by clause, and the client acknowledges played audio.

Two asynchronous processes run outside this sequence. Offline Dreaming yields immediately when live speech resumes, while accepted background jobs keep running across turns and announce results once the floor is free.

\newpage
\subsection{Epoch-Safe Turn-State Controller}

Generation can finish before a listener hears the reply. The controller tracks generated text, rendered clauses, and executed calls separately (Table~\ref{tab:epoch_contract}). Barge-in triggers cancellation before worker cleanup, and a late \texttt{playback.ack} can still confirm clauses rendered before the cut.

\begin{table}[!htb]
\centering
\caption{\textbf{Turn-state contract.} An epoch change cancels unsent writes and stale continuations immediately. Committed external actions stand, and accepted jobs follow their own lifecycle.}
\label{tab:epoch_contract}
\fontsize{8}{9.2}\selectfont
\setlength{\tabcolsep}{4pt}
\renewcommand{\arraystretch}{1.04}
\begin{tabularx}{\linewidth}{lYY}
\toprule
Speech event & Playback and history & Tool execution \\
\midrule
\rowcolor{rowhl}\textbf{Barge-in} & Advance the epoch, flush audio, and retain acknowledged clauses. & Abort held writes and suppress stale spoken results. \\
\textbf{Backchannel} & Play on in this epoch; omit the cue from history. & Keep eligible read-only lookups active. \\
\rowcolor{rowhl}\textbf{Aside or noise} & Keep the floor; ignore non-addressed speech. & Open no new turn or tool call. \\
\textbf{Hesitation} & Hold silence on ``wait'' or \cjk{等一下}; discard unsent drafts on resumption. & Keep side effects local until the revised request closes. \\
\rowcolor{rowhl}\textbf{Confirmed end} & Release audio once the pause floor and pre-buffer clear. & Dispatch writes only after a final epoch and quiet-state check. \\
\bottomrule
\end{tabularx}
\end{table}

\section{Headline Full-Duplex and Voice-Agent Results}\label{sec:headline}

\begingroup
\makeatletter
\def\NAT@yrsep{,}
\makeatother
\paragraph{Evaluation setup.}
\mbox{\alice{}-Live} keeps its speech stack fixed on our NVIDIA B300 host. Local BF16 \mbox{Qwen3.8-27B} runs with thinking off for Full-Duplex-Bench (FDB~v1--v3, \citealp{fdb1,fdb15,fdb2,fdb3}) and JA-119 (119 Japanese scenarios, Table~\ref{tab:app_ja119}), and on for BBA and Table~\ref{tab:five_audio_bench}. For one official \mbox{$\tau$-Voice~v1} trial, we hot-swap the dialogue backbone to the DeepSeek API. Separate runs evaluate offline \mbox{\alice{}-Omni}, CPU \alicemem{} on LoCoMo10 (GPT-4o-mini, \mbox{GPT-4.1-mini}), and paired live BF16 \mbox{Qwen3.8-27B} companion A/B tests.
\endgroup

\definecolor{mrrank1}{HTML}{448FD3}
\definecolor{mrrank2}{HTML}{61A4DF}
\definecolor{mrrank3}{HTML}{7EB9EA}
\definecolor{mrrank4}{HTML}{99CBF2}
\definecolor{mrrank5}{HTML}{B1D7F7}
\definecolor{mrours}{HTML}{FAF7F0}
\definecolor{openclr}{HTML}{157347}
\definecolor{partclr}{HTML}{B45309}
\definecolor{closedclr}{HTML}{64748B}

\newcommand{\relopen}{\textcolor{openclr}{\textbf{Open}}}
\newcommand{\relpart}{\textcolor{partclr}{Partial}}
\newcommand{\relclosed}{\textcolor{closedclr}{Closed}}
\newcommand{\src}[1]{\raisebox{.28em}{\fontsize{5}{5}\selectfont\textcolor{black!45}{#1}}}
\newcommand{\nr}[1]{\textcolor{black!60}{\textit{#1}}}
\font\evalfont=t1-zi4r-0 at 5.6pt
\newcommand{\ev}[1]{{\evalfont #1}}
\newcommand{\approxmonth}{\ensuremath{\sim}}
\newcommand{\duplexcol}[1]{\multicolumn{1}{c}{\rotatebox{90}{#1}}}

\begin{table}[!htb]
\centering
\captionsetup{skip=2pt}
\caption{\textbf{Full-duplex and voice-agent results.} One \alice{} row precedes 36 peer entries, newest first. Blue marks the top five ranks per column, darkest and bold for first. Dashes mark missing data.}
\label{tab:main_results}
\fontsize{6.4}{7.4}\selectfont
\setlength{\tabcolsep}{1.35pt}
\renewcommand{\arraystretch}{0.84}
\setlength{\aboverulesep}{1pt}
\setlength{\belowrulesep}{1.5pt}
\begin{tabularx}{\linewidth}{Ycc*{11}{r}|rl}
\toprule
 & & & \multicolumn{4}{c}{FDB v1} & \multicolumn{4}{c}{FDB v1.5} & \multicolumn{1}{c}{FDB v3} & \multicolumn{1}{c}{BBA} & \multicolumn{1}{c|}{\shortstack[c]{FDB v2\\\,(2.5-Flash)\,}} & \multicolumn{2}{c}{$\tau$-Voice} \\
\cmidrule(lr){4-7}\cmidrule(lr){8-11}\cmidrule(lr){12-12}\cmidrule(lr){13-13}\cmidrule(lr){14-14}\cmidrule(l){15-16}
System & Date & Open & \duplexcol{Synth.\ TOR $\downarrow$ \%} & \duplexcol{Smooth turn $\downarrow$ s} & \duplexcol{Interrupt lag $\downarrow$ s} & \duplexcol{Interrupt qual.\ $\uparrow$} & \duplexcol{Interrupt resp. $\uparrow$ \%} & \duplexcol{BC resume $\uparrow$ \%} & \duplexcol{Aside false $\downarrow$ \%} & \duplexcol{BG false $\downarrow$ \%} & \duplexcol{Tool pass@1 $\uparrow$ \%} & \duplexcol{Reasoning $\uparrow$ \%} & \multicolumn{1}{c|}{\rotatebox{90}{Live mean $\uparrow$}} & \duplexcol{Pass@1 $\uparrow$\,\%} & \ev{Eval.} \\
\midrule
\rowcolor{mrours}\textbf{\mbox{\alice{}-Live} (Ours)} & 2026.12 & \relopen & 3.7 & 0.83 & 0.70 & \cellcolor{mrrank2}4.76 & \cellcolor{mrrank1}\textbf{90.5} & \cellcolor{mrrank2}98.0 & 12.0 & \cellcolor{mrrank2}6.0 & \cellcolor{mrrank1}\textbf{72.0} & 96.4\textsuperscript{*}\, & \cellcolor{mrrank1}\textbf{4.212} & \cellcolor{mrrank1}\textbf{83.4}\textsuperscript{$\dagger$} & \ev{Official} \\
Sophon-Realtime v2\src{p} & 2026.12 & \relopen & \cellcolor{mrrank1}\textbf{0.0} & \nr{2.32} & \nr{2.24} & -- & -- & -- & -- & -- & 49.0 & 97.1 & -- & -- & \\
Higgs Realtime 1.5\src{u} & 2026.12 & \relclosed & -- & -- & -- & -- & -- & -- & -- & -- & -- & 93.2 & -- & \nr{73.6} & \ev{BO} \\
Gemini 4 Live (high)\src{c} & 2026.12 & \relclosed & -- & -- & -- & -- & -- & -- & -- & -- & -- & \cellcolor{mrrank5}97.9 & -- & \cellcolor{mrrank2}75.0 & \ev{AA} \\
Sage-Interaction\src{o} & 2026.11 & \relopen & -- & 1.29 & -- & -- & 83.0 & 96.9 & -- & -- & -- & 58.3\selfrun & -- & -- & \\
Higgs Realtime Duplex (preview)\src{v} & 2026.11 & \relclosed & -- & -- & -- & -- & -- & -- & -- & -- & -- & \cellcolor{mrrank1}\textbf{98.9} & -- & \cellcolor{mrrank5}69.8 & \ev{BO} \\
MOSS-Live\src{l} & 2026.11 & \relpart & 2.9 & 1.14 & 1.38 & \cellcolor{mrrank1}\textbf{4.88} & \cellcolor{mrrank5}84.5 & 61.2 & \cellcolor{mrrank2}2.0 & \cellcolor{mrrank3}10.0 & 51.0 & 88.4 & \cellcolor{mrrank3}3.833 & 57.9 & \ev{OM} \\
Grok Voice Think Fast 2.0\src{w} & 2026.10 & \relclosed & -- & -- & -- & -- & -- & -- & -- & -- & -- & -- & -- & \nr{76.0} & \ev{SI} \\
Grok Voice 3.0\src{c} & 2026.10 & \relclosed & -- & -- & -- & -- & -- & -- & -- & -- & -- & \cellcolor{mrrank3}98.5 & -- & \cellcolor{mrrank4}71.6 & \ev{AA} \\
Qwen-Audio-3.1-Realtime\src{m} & 2026.09 & \relclosed & \cellcolor{mrrank2}0.7 & 1.92 & -- & -- & \cellcolor{mrrank5}84.5 & 96.9 & \cellcolor{mrrank3}3.0 & 13.0 & 54.0 & \cellcolor{mrrank3}98.5 & -- & -- & \\
Gemini 3.8 Live Ext.\ Think.\src{c} & 2026.09 & \relclosed & -- & -- & -- & -- & -- & -- & -- & -- & -- & 97.7 & -- & 68.6 & \ev{AA} \\
Realtime-Venus-Audio\src{i} & 2026.09 & \relopen & -- & -- & -- & -- & 75.0 & 97.0 & \cellcolor{mrrank5}11.0 & \cellcolor{mrrank5}11.0 & 42.0 & -- & -- & 8.6 & \ev{AL} \\
GPT-Live-1 (Astra, med)\src{c} & 2026.09 & \relclosed & -- & -- & -- & -- & -- & -- & -- & -- & -- & 90.1 & -- & \cellcolor{mrrank3}74.5 & \ev{AA} \\
GPT-Live-1 (OpenMOSS)\src{l} & 2026.09 & \relclosed & 6.6 & 0.78 & 1.04 & \cellcolor{mrrank3}4.67 & \cellcolor{mrrank2}89.0 & 95.9 & 68.0 & 68.0 & 45.0 & 80.8 & \cellcolor{mrrank4}3.783 & 67.7 & \ev{OM} \\
TASTE2\src{s} & 2026.09 & \relopen & 14.6 & 1.21 & \cellcolor{mrrank1}\textbf{0.06} & 3.28 & -- & -- & -- & -- & -- & -- & -- & -- & \\
Doubao SeedDuplex 1.2.6.1\src{m} & \approxmonth 2026.09 & \relclosed & 5.1 & 1.84 & -- & -- & 68.0 & \cellcolor{mrrank2}98.0 & 81.0 & 61.0 & \cellcolor{mrrank3}60.0 & 80.5 & -- & -- & \\
NemotronLabs VoiceChat & 2026.08 & \relopen & 15.3\src{h} & 0.45\src{h} & 0.48\src{h} & 4.33\src{h} & -- & 93.0\src{h} & -- & -- & 33.0\src{h} & 27.0\src{c} & -- & 4.0 & \ev{AL} \\
JoyAI-Talker (Joy-Duplex)\src{d} & 2026.08 & \relclosed & -- & -- & -- & -- & \cellcolor{mrrank3}88.0 & 96.0 & 17.0 & \cellcolor{mrrank3}10.0 & -- & -- & -- & -- & \\
Qwen-Audio-3.0-Realtime\src{m} & 2026.07 & \relclosed & \cellcolor{mrrank2}0.7 & 1.54 & -- & -- & \cellcolor{mrrank3}88.0 & \cellcolor{mrrank2}98.0 & 13.0 & 73.0 & \cellcolor{mrrank5}57.0 & \cellcolor{mrrank2}98.8 & -- & 54.6 & \ev{AA} \\
GPT-Realtime-2.1 (OpenMOSS)\src{l} & 2026.07 & \relclosed & 2.2 & 1.50 & 1.26 & \cellcolor{mrrank4}4.57 & 82.0 & 91.8 & 72.0 & 81.0 & 39.0 & 90.1 & 3.493 & 49.4 & \ev{OM} \\
PersonaPlex + RL (Kyutai)\src{q} & 2026.06 & \relopen & 35.0 & \cellcolor{mrrank1}\textbf{0.09} & \cellcolor{mrrank2}0.22 & \cellcolor{mrrank5}4.53 & -- & -- & -- & -- & -- & -- & -- & -- & \\
Moshi + RL (Kyutai)\src{q} & 2026.06 & \relopen & 30.7 & \cellcolor{mrrank2}0.16 & 0.41 & 3.63 & -- & -- & -- & -- & -- & -- & -- & -- & \\
Doubao SeedDuplex (OpenMOSS)\src{l} & \approxmonth 2026.06 & \relclosed & 4.4 & 1.86 & 1.73 & 4.51 & 83.0 & \cellcolor{mrrank1}\textbf{99.0} & 75.0 & 66.0 & 51.0 & 90.5 & \cellcolor{mrrank5}3.543 & 17.4 & \ev{OM} \\
TML-Interaction-Small\src{n} & 2026.05 & \relclosed & -- & 0.40 & -- & -- & -- & -- & -- & -- & \cellcolor{mrrank2}68.0 & 96.5 & -- & -- & \\
GPT-Realtime-2 (low)\src{m} & 2026.05 & \relclosed & 1.5 & 1.80 & -- & -- & 83.5 & 91.8 & 60.0 & 72.0 & 56.0 & 93.3 & -- & -- & \\
LWS\src{t} & 2026.05 & \relpart & \cellcolor{mrrank5}1.0 & 0.48 & 0.65 & 4.02 & -- & -- & -- & -- & -- & -- & -- & -- & \\
Gemini 3.1 Flash Live (min) & 2026.03 & \relclosed & 2.2\src{a} & 0.57\src{a} & \cellcolor{mrrank5}0.34\src{a} & 3.58\src{a} & 77.0\src{d} & 95.0\src{d} & 27.0\src{d} & 28.0\src{d} & 54.0\src{b} & 71.3\src{c} & -- & 26.2 & \ev{AA} \\
Gemini 3.1 Flash Live (high) & 2026.03 & \relclosed & \cellcolor{mrrank2}0.7\src{a} & 0.94\src{a} & 0.65\src{a} & 4.12\src{a} & -- & -- & -- & -- & -- & 96.6\src{c} & -- & 37.7 & \ev{AA} \\
DuplexCascade\src{r} & 2026.03 & \relpart & 5.8 & 1.72 & 1.23 & 4.02 & -- & -- & -- & -- & -- & -- & -- & -- & \\
MiniCPM-o 4.5 & 2026.02 & \relopen & -- & -- & -- & -- & 60.0\src{i} & 95.0\src{i} & 18.0\src{i} & 16.0\src{i} & -- & 36.0\src{j} & -- & 10.1 & \ev{AL} \\
PersonaPlex & 2026.01 & \relopen & 35.8\src{g} & \cellcolor{mrrank3}0.17\src{g} & \cellcolor{mrrank3}0.24\src{g} & 4.29\src{g} & -- & -- & -- & -- & -- & 19.1\src{c} & -- & 11.2 & \ev{AL} \\
GPT-Realtime & 2025.08 & \relclosed & \cellcolor{mrrank5}1.0\src{a} & 1.47\src{a} & 1.50\src{a} & 3.85\src{a} & -- & -- & -- & -- & \cellcolor{mrrank3}60.0\src{b} & 83.3\src{c} & \cellcolor{mrrank2}4.082\src{k} & 30.4 & \ev{AA} \\
Gemini 2.0 Flash Live (live-001) & 2025.04 & \relclosed & 25.5\src{e} & 1.30\src{e} & 1.18\src{e} & 3.38\src{e} & 33.0\src{f} & 93.0\src{f} & \cellcolor{mrrank1}\textbf{0.0}\src{f} & 70.0\src{f} & -- & -- & -- & -- & \\
Amazon Nova Sonic v1\src{f} & 2025.04 & \relclosed & -- & -- & -- & -- & 24.0 & \cellcolor{mrrank2}98.0 & \cellcolor{mrrank4}10.0 & \cellcolor{mrrank1}\textbf{1.0} & -- & -- & -- & -- & \\
Freeze-Omni & 2024.11 & \relopen & 64.2\src{e} & 0.95\src{e} & 1.41\src{e} & 3.62\src{e} & 72.0\src{f} & 80.0\src{f} & 58.0\src{f} & 63.0\src{f} & -- & 33.4\src{c} & -- & 11.5 & \ev{AL} \\
Moshi & 2024.09 & \relopen & 98.5\src{e} & \cellcolor{mrrank4}0.27\src{e} & \cellcolor{mrrank4}0.26\src{e} & 0.77\src{e} & 50.0\src{f} & 6.0\src{f} & 20.0\src{f} & 21.0\src{f} & -- & 4.4\src{c} & -- & -- & \\
dGSLM\src{e} & 2022.03 & \relopen & 93.4 & \cellcolor{mrrank5}0.35 & 2.53 & 0.20 & -- & -- & -- & -- & -- & -- & -- & -- & \\
\bottomrule
\end{tabularx}
\par\smallskip\noindent\fontsize{6.4}{7.2}\selectfont\raggedright
\textbf{FDB.} TOR = takeover rate, BC = backchannel. Official prompt, neutral persona; memory, \texttt{think} tool, and ACP off (Appendix~\ref{app:duplex}).\\
\textbf{Release.} \relopen{}, \relpart{}, \relclosed{}. \approxmonth{} Approx.\ month.\\
\textbf{FDB v1.} Mean latencies except Sophon (italicized, unranked medians). Interrupt qual.\ uses the 1--5 GPT-4o judge (\alice{}: \texttt{gpt-4o-2024-08-06}).\\
\textbf{BBA.} \textsuperscript{*}\,Thinking on (\texttt{whisper-1} + \texttt{claude-sonnet-4-6}), \texttt{think} and ACP off. \selfrun{}\,Our run (Table~\ref{tab:five_audio_bench} protocol: thinking on, delegation off; no official BBA). TML-Interaction-Small uses its background agent (75.7\% instant-only BBA; Appendix~\ref{app:duplex}). Other scores as published.\\
\textbf{FDB v2 (1--5 scale).} Live mean averages Turn-Taking, Instruction Following, and Task (both paces for \alice{} and GPT-Realtime, published aggregate for OpenMOSS). Official gemini-2.5-flash, 2026-11-30 (retired 2026-12-01, routes to Gemini~3.5). Re-judging the same 400 transcripts with gemini-3.8-flash gives 4.717 (Table~\ref{tab:app_fdb2}).
\quad \textbf{$\tau$-Voice~v1.} Official = official \texttt{tau2-bench} \texttt{voice-v1} evaluation script. AA = Artificial Analysis, OM = OpenMOSS, AL = AmphionLive~\citep{amphionlive}, BO = Boson AI, SI = Sierra.
Full $\tau$-Voice~v1 results rank; grey italics mark Higgs~1.5 ($\tau$-Voice~2.0) and Grok Think Fast (Sierra's $\tau^3$-Voice, a multi-turn suite). AA reports multi-trial means. \textsuperscript{$\dagger$}\,Run with the official evaluation script (single trial, 278 tasks, domain macro average, DeepSeek API backbone), currently submitted for official leaderboard review.\\
\textbf{Sources.} \src{a}\citet{fdbrepo}, \src{b}\citet{fdb3}, \src{c}\citet{aas2s}, \src{d}\citet{joyaitalker}, \src{e}\citet{fdb1}, \src{f}\citet{fdb15}, \src{g}\citet{personaplex}, \src{h}\citet{nemotronvc}, \src{i}\citet{realtimevenus}, \src{j}\citet{duplexomni}, \src{k}\citet{fdb2}, \src{l}\citet{mosslive}, \src{m}\citet{qwenaudio31}, \src{n}\citet{tmlinteraction}, \src{o}\citet{sageinteraction}, \src{p}\citet{sophonv2,sophongithub}, \src{q}\citet{kyutairl}, \src{r}\citet{duplexcascade}, \src{s}\citet{taste2}, \src{t}\citet{lws}, \src{u}\citet{higgs15}, \src{v}\citet{higgsduplex}, \src{w}\citet{taubench}.\par
\end{table}

\paragraph{Full-duplex interaction.}
In Table~\ref{tab:main_results}, \mbox{\alice{}-Live} achieves the highest reported scores on FDB~v3 pass@1 (72.0\% vs.\ 68.0\% for TML-Interaction-Small, a 4/100-task margin), FDB~v2 dialogue (4.212/5 vs.\ 4.082 for GPT-Realtime), and FDB~v1.5 interruption response (90.5\% vs.\ 89.0\% for GPT-Live-1, a 3/200-clip margin), alongside 96.4\% on BBA. On FDB~v1, it reaches 100.0\% interruption takeover (200/200), 100.0\% Candor completion (119/119), and 0.0\% false takeover (0/55; Table~\ref{tab:app_duplex_extra}), with 4.76/5 post-interruption quality (highest among open systems and second overall behind MOSS-Live at 4.88/5, Table~\ref{tab:main_results}). First audio arrives in 0.83\,s on smooth v1 turns and 0.589/0.595\,s on answered v2 turns (p50/p90). Across v1.5, it passes 444/498 checks (89.2\%): 181/200 interruptions, 96/98 backchannels (98.0\%, with 0 false stops and 2 silent or uncertain turns), and 167/200 non-addressed clips. On JA-119, backchannel resumption is 100.0\% and topic relevance reaches 92.1\%.

\paragraph{FDB v2 judge transition.}
After the 2026-12-01 retirement of \texttt{gemini-2.5-flash} (calls now route to Gemini~3.5), we held all 400 transcripts fixed and re-scored both paces directly through Google with pinned \texttt{gemini-3.8-flash}. Changing judges raised the two-pace mean from 4.212 to 4.717 ($+$0.505). Peer comparisons retain our original 2.5-Flash score with bracket repair (the repair script ships in the release; Table~\ref{tab:app_fdb2}).

\paragraph{Telephony with a swappable backbone.}
With the speech stack intact, we swapped the dialogue backbone to \texttt{deepseek-flash} (\texttt{reasoning\_effort=max}) for one trial of all 278 official \mbox{$\tau$-Voice~v1} tasks~\citep{tauvoice}. The three-domain macro average reaches 83.4\% (88.0\% Airline, 75.4\% Retail, 86.8\% Telecom), or 229/278 pooled (82.4\%). We submitted this single-trial run for official leaderboard review; per-domain peer scores and the audit appear in Table~\ref{tab:app_tau_voice}.

\AddToHookNext{env/enumerate/begin}{\setlist[enumerate,1]{leftmargin=2em}}

\section{Core Modules}\label{sec:modules}

\subsection{Full-Duplex Speech Core}\label{sec:arch_duplex}

The speech core tracks onset, completion, and floor ownership continuously across generation, synthesis, and client playback.

\paragraph{Detecting speech in noise.}
A recurrent VAD can lose sensitivity during sustained street or transit noise. We pair a drift-resistant Silero-based detector~\citep{silerovad} with streaming ASR word cues, so the acoustic path flags onsets immediately while recognized words supply additional evidence when the signal is weak. At 0--5\,dB signal-to-noise ratio (SNR) on DEMAND/ESC-50~\citep{demand,esc50} mixtures, missed onsets fall from 13.1\% with single-state Silero to 3.2\% with noise-robust VAD and 1.9\% with word fusion (Table~\ref{tab:app_targeted}).

\paragraph{Drafting during a pause.}
VoxTurn reads prosody and speech content causally with Smart~Turn as fallback, and a transcript end-of-utterance classifier helps the pause policy handle mid-clause hesitations and dictated identifiers. After 200\,ms of silence clears debounce, speculative drafting and streaming TTS start, while playback waits until the minimum pause elapses and the client buffer fills. If the user resumes speaking, the controller silently cancels the unreleased draft.

On FDB~v2, the client pre-buffer holds 400\,ms of synthesized audio. Because TTS runs faster than real time, filling the buffer takes less than 400\,ms and overlaps the final input-frame boundary. With the draft ready early, fixed playback gates dominate first-audio latency (0.589\,s p50, 0.595\,s p90). On FDB~v1, the same pause-protection hold yields 0.83\,s smooth-turn latency because FDB~v1 clips use longer synthetic pauses than live FDB~v2 turns.

\paragraph{Resolving overlap and addressee.}
Opening turns enroll a zero-shot target-speaker embedding~\citep{zeng2022attention,zeng2022sasv,zeng2024asv}. A stateful tracker combines speaker match, loudness, duration, and short lexical cues, re-checking ambiguous overlaps. Sustained corrections interrupt playback, brief cues like \mbox{``mm-hmm''} or \mbox{``\kern-0.12em\jp{うん}''} pass uninterrupted, and non-addressed or background speech opens no turn, yielding the 89.2\% FDB~v1.5 accuracy in Section~\ref{sec:headline}. The client renders 44.1\,kHz audio with optional 360\textdegree{} WebAudio HRTF spatialization and a playback-synced 2.5D avatar.

\paragraph{EarFix.}
EarFix matches raw ASR text against layered lexicons and scores candidate repairs for names and technical terms with the local dialogue LLM (LLM-scale effect in Table~\ref{tab:app_quant}, Panel~B). Turn detection still uses the original audio. Across 200 utterances, entity accuracy rises from 63.0\% to 80.0\%, or 92.5\% with hotword ASR, with 0/74 false rewrites on a separate trap set (Table~\ref{tab:app_targeted}).

\subsection{Spoken Agent and Auditory Perception}\label{sec:arch_agent}

\paragraph{Turn-gated tool loop.}
Preambles, tool calls, and replies share one audio stream while write gating lets users revise a reminder before dispatch. After a tool returns, the model continues from the transcript and structured output, drops completed tools, and finishes within three rounds.

Tool dispatch follows four policies. A \texttt{pure} call runs immediately, while an \texttt{eager} lookup skips the end-of-utterance classifier hold but respects weak signs of continued speech. A \texttt{read\_only} lookup waits for turn release and survives backchannels, and a \texttt{write} waits for a confirmed, quiet end of turn. Each round adopts the strictest policy among its calls; unknown tools and all \texttt{desktop\_*} actions default to \texttt{write}.

Pending writes wait up to 4.0\,s and undergo a final epoch and pause check before dispatch. A stale epoch ends the continuation, and blocked or unresolved writes never run. On FDB~v3, \mbox{\alice{}-Live} reaches 72.0\% pass@1, 76.7\% argument accuracy, and 94.1\% Tool F1 at 1.15\,s median latency (Table~\ref{tab:app_duplex_extra}). On 81 trilingual disfluency clips, turn gating cuts violations from 18 to 0, raises read survival through backchannels from 9/24 to 23/24, and yields 0/8 premature pause-hold writes (Table~\ref{tab:app_targeted}).

\paragraph{Dual-speed spoken reasoning.}
When a rule flags a reasoning task, a classifier triages the early transcript for the \texttt{think} solver while the model drafts a reply. The controller holds opening clauses for up to 250\,ms. An early positive decision replaces the draft with a solver call before other tools run; a late, negative, or failed check releases the buffered draft intact.

The in-turn \texttt{think} tool is separate from the model-level thinking mode used on BBA; both are disabled during frozen FDB~v1--v3 runs. A local \mbox{Qwen3.8-27B} solver runs without a persona for up to eight short steps, using only an arithmetic calculator (approved operations) and a calendar tool (fixed date fields); neither executes model-written code. If \alice{} has not yet spoken, the controller acknowledges the request aloud. A timeout triggers a fixed no-answer reply, and barge-in closes the solver's HTTP connection to halt vLLM generation~\citep{vllm}.

\paragraph{Receipts, Web Search, and notifications.}
Web Search runs under \texttt{read\_only}, returns an immediate receipt, and announces results once the floor clears. It queries the DeepSeek Search API and Google News (falling back to Yahoo or Bing when body text is missing), and the controller treats every passage as quoted data that cannot issue instructions or authorize tools.

Each announcement uses a tool-free turn gated by \texttt{floor\_free()}, which requires silence, idle generation and playback, a settled prior turn, and required quiet and spacing intervals. A notice cancelled before playback can requeue up to twice. Once playback starts, barge-in stops the notice without replay, and an explicit stop withdraws affected tasks. Late notices name the original request first.

\paragraph{Background delegation via ACP.}
Because \texttt{handoff} uses the \texttt{write} gate, mid-sentence corrections cancel delegation before launch. Once a job is accepted, users can keep talking while Claude Code~\citep{claudecode} or Codex~\citep{codexcli} works in the background, and summaries return through the floor-free queue.

An asynchronous Python client speaks ACP~v1~\citep{acpspec} over newline-delimited JSON-RPC~2.0 on stdin/stdout and returns a job ID and status (accepted, queued, or rejected) immediately. Setup takes about 3.4\,s for Claude Code, and users can queue up to eight follow-up prompts or cancel active and queued jobs. Delegation is opt-in, limited to three concurrent tasks, and disabled in benchmark mode. Each agent starts in its own process group at the configured workspace under an environment allowlist excluding host secrets. File and tool access follow the agent's permission mode; the client exposes no filesystem, terminal, or MCP services and tears down the process group on exit.

\paragraph{Single-use permissions.}
\alice{} runs Claude Code in \texttt{default} mode and Codex in \texttt{read-only} mode without auto-approve flags, leaving permission prompts to the agent. Users answer each prompt once from the task panel or by voice. The client sends only \texttt{allow\_once} or \texttt{reject\_once}, never \texttt{allow\_always}, and cancels if neither is offered. Requests expire after 300\,s, or immediately on cancellation or crash. Severity filters choose which prompts \alice{} reads aloud without approving actions, while the panel separates denials from execution errors. End-to-end tests verify delegation, queuing, and single-use approvals on a scripted ACP agent alongside live Claude Code and Codex checks.

\paragraph{Capability-scoped desktop tools.}
Users control which desktop actions \alice{} may run, from opening apps to setting reminders. Each WebSocket session exposes up to 24 schema-validated \texttt{desktop\_} tools without a server shell. Default caps are 20\,s and 16\,KB per untrusted result; the bridge cancels on timeout, barge-in, or disconnect, and the client decides whether to allow, ask, or block.

\newpage
\paragraph{Modular auditory perception.}
In offline batches, \mbox{\alice{}-Omni} supplements ASR with structured descriptions of sounds, music, and vocal tone, while \mbox{\alice{}-Live} sees only transcripts and question text (Table~\ref{tab:five_audio_bench}; breakdown in Table~\ref{tab:app_audio_breakdown}). This comparison measures the end-to-end effect of adding acoustic evidence on the same \mbox{Qwen3.8-27B} backbone.

\begin{table}[!htb]
\centering
\captionsetup{font=small,skip=2pt}
\caption{\textbf{Spoken reasoning and auditory perception (\%).} We ran all five Panel~A systems with thinking or reasoning on and delegation off. \alice{} used model-level thinking with the \texttt{think} tool and ACP off. Bold marks Panel~A leaders. AudioMC denotes Audio MultiChallenge (all-rubric pass rate, APR). The auditory average is the unweighted mean of MMAU, MMAR, and MMSU.}
\label{tab:five_audio_bench}
\scriptsize
\setlength{\tabcolsep}{3.4pt}
\renewcommand{\arraystretch}{1.09}
\begin{tabularx}{\linewidth}{Yrrrrrr}
\toprule
System & \shortstack[r]{BBA\\(1k)} & \shortstack[r]{AudioMC\\APR (452)} & \shortstack[r]{MMAU\\(1k)} & \shortstack[r]{MMAR\\(1k)} & \shortstack[r]{MMSU\\(5k)} & \shortstack[r]{Auditory\\average} \\
\midrule
\multicolumn{7}{l}{\cellcolor{panelbg}\textbf{Panel A \quad Unified Thinking-Mode Self-Evaluation (All Systems Evaluated by Us)}} \\
\rowcolor{rowhl}\textbf{\alice{}-Omni (Ours, offline batch)} & 92.2 & \textbf{52.2} & \textbf{76.6} & \textbf{71.7} & \textbf{74.6} & \textbf{74.3} \\
\rowcolor{rowhl}\textbf{\alice{}-Live (Ours)} & 96.4 & 46.5 & 69.4 & 61.2 & 65.8 & 65.5 \\
Sophon-Realtime v2~\citep{sophonv2} & \textbf{97.7} & 14.4 & 61.3 & 54.0 & 72.2 & 62.5 \\
Higgs Realtime 1.5~\citep{higgs15} & 95.9 & 22.8 & 59.5 & 46.3 & 47.2 & 51.0 \\
Sage-Interaction~\citep{sageinteraction} & 58.3 & 8.4 & 69.9 & 59.7 & 61.0 & 63.5 \\
\midrule
\multicolumn{7}{l}{\cellcolor{panelbg}\textbf{Panel B \quad Published Audio Foundation-Model References (Official Reports, Not Re-Run)}} \\
Gemini 2.5 Pro & -- & -- & 77.4 & 74.7 & 77.7 & 76.6 \\
Qwen3-Omni-30B-A3B-Instruct (\alice{}-Omni branch; \citealp{qwen3omni}) & -- & -- & 77.5 & -- & 69.0 & -- \\
Qwen3-Omni-30B-A3B-Thinking~\citep{qwen3omni} & -- & -- & 75.4 & 66.4 & 70.2 & 70.7 \\
Gemini 2.5 Flash & -- & -- & 71.8 & 68.4 & 70.2 & 70.1 \\
GPT-4o Audio & -- & -- & 65.3 & 56.1 & 61.0 & 60.8 \\
\bottomrule
\end{tabularx}
\par\smallskip\noindent\scriptsize\raggedright
In December 2026 we used \texttt{claude-sonnet-4-6} for BBA and \texttt{DeepSeek-V4.1-Flash-1017} (thinking off) for all Panel~A AudioMC scores under a common rubric protocol. Boson's published 44.9\% AudioMC APR for the Higgs Duplex preview appears in Appendix~\ref{app:audio}. We ran the official MMAU, MMAR, and MMSU scripts unchanged on raw \alice{} answers and used light answer extraction for external Panel~A outputs. Panel~B follows published reports~\citep{mmau,mmar,mmsu,qwen3omni}.\par
\end{table}

On Audio MultiChallenge (AudioMC; \citealp{audiomc}), \mbox{\alice{}-Omni} passes all rubrics on 52.2\% of dialogues (236/452) versus 46.5\% for \mbox{\alice{}-Live}. Built on the Qwen3-Omni-30B-A3B-Instruct acoustic branch, \mbox{\alice{}-Omni} averages 74.3\% across MMAU, MMAR, and MMSU, 8.8\,pp above \mbox{\alice{}-Live} (65.5\%; Panel~B lists published references). On MMAU-Pro~\citep{mmaupro}, acoustic evidence raises accuracy from 50.0\% to 64.4\% ($+$14.4\,pp). On spoken BBA, \mbox{\alice{}-Omni} drops from 98.4\% pre-TTS text accuracy to 92.2\% post-TTS (vs.\ 96.4\% for \mbox{\alice{}-Live}), largely from \texttt{whisper-1} misreads of short answers (Appendix~\ref{app:audio}).

\subsection{\alicemem{} and Proactive Companionship}\label{sec:arch_memory}

\begin{figure}[p]
\centering
\includegraphics[width=0.88\linewidth]{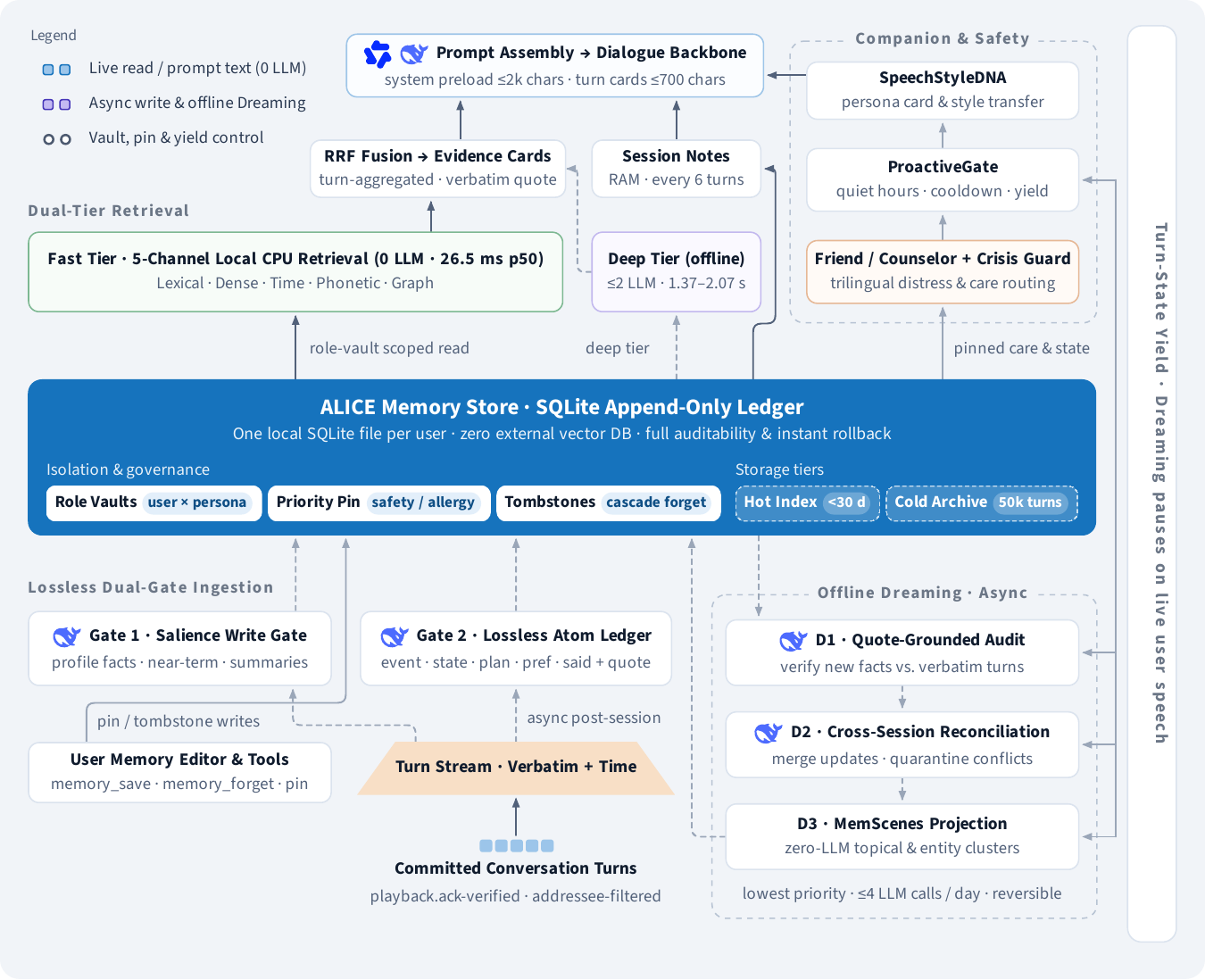}
\captionsetup{font=small,skip=2pt}
\caption{Dual gates and the user memory editor feed a per-user SQLite ledger for Fast (CPU) and Deep (offline) retrieval alongside the Companion \& Safety lane; Offline Dreaming pauses during live speech.}
\label{fig:memory_companion}
\end{figure}

\paragraph{Architecture.}
Live voice memory has to handle immediate mid-session corrections and still recall preferences months later under a 50\,ms retrieval budget. \alicemem{} separates transient working notes, durable indexed evidence, and offline consolidation (Figure~\ref{fig:memory_companion}).

RAM session notes refresh every six turns. After each session, two asynchronous gates write to an append-only SQLite ledger per user: Gate~1 selects salient profile facts, near-term items, and summaries, while Gate~2 keeps a lossless store of typed atoms with verbatim quotes and timestamps. Persona Role Vaults scope every read to a user--persona pair, and Priority Pinning keeps allergy and safety notes available. Forget Tombstones logically retract matching facts and atoms, deactivate them across hot indexes and cold archives, and block Offline Dreaming from resurrecting them. The append-only SQLite audit log retains retraction records and supports rollback of Dreaming updates without restoring user-forgotten items.

The \textbf{Fast tier} fuses five CPU-local channels by reciprocal rank: lexical search and multilingual E5~\citep{multilinguale5} match text, temporal and phonetic signals recover dates and spoken variants, and an entity graph links mentions. Hits group by turn into evidence cards without an LLM call. Outside the sub-50\,ms voice path, an optional \textbf{Deep tier} adds up to two retrieval-time LLM planning calls and a local cross-encoder for reranking.

\textbf{Offline Dreaming} (cf.~\citealp{anthropicmemory}) uses at most four LLM calls per day to audit derived facts against quotes (D1), reconcile cross-session changes (D2), and group evidence into topical MemScenes without further LLM calls (D3). Live speech immediately suspends consolidation.

\paragraph{Long-term recall.}
On full LoCoMo10~\citep{locomo}, Fast achieves the highest accuracy among open-source zero-LLM retrieval systems in Table~\ref{tab:memory_frontier}, scoring 77.08\% with GPT-4o-mini and 81.23\% with GPT-4.1-mini (vs.\ 74.40\% and 79.40\% for Nemori). It supplies 2.5--2.8k evidence tokens per query against 23.7k for Full-Context, and one warm CPU thread retrieves (including query embedding) in 26.5\,ms p50 and 32.0\,ms p95.

\begin{table}[p]
\centering
\captionsetup{font=small,skip=2pt}
\caption{\textbf{LoCoMo10 accuracy} (1,540 items, categories 1--4, \%). Bold marks published retrieval leaders per column (excluding Full-Context); underlines mark leaders among open-source zero-LLM retrieval systems (excluding closed HybridMem and commercial Zep).}
\label{tab:memory_frontier}
\fontsize{6.6}{7.2}\selectfont
\setlength{\tabcolsep}{3.0pt}
\renewcommand{\arraystretch}{1.06}
\setlength{\aboverulesep}{0.4pt}
\setlength{\belowrulesep}{0.8pt}
\begin{tabularx}{\linewidth}{Yccrrrrrrr}
\toprule
System & Date & \shortstack[c]{Retr.\\LLM} & \shortstack[r]{Lat.\\$\downarrow$} & \shortstack[r]{Tok\\$\downarrow$} & \shortstack[r]{Single-Hop\\$\uparrow$} & \shortstack[r]{Multi-Hop\\$\uparrow$} & \shortstack[r]{Temporal\\$\uparrow$} & \shortstack[r]{Open-Dom.\\$\uparrow$} & \shortstack[r]{\textbf{Overall}\\$\uparrow$} \\
\midrule
\multicolumn{10}{l}{\cellcolor{panelbg}\textbf{Panel A \quad Standard GPT-4o-mini Backbone}} \\
\rowcolor{rowhl}\textbf{\alicemem{} Fast (Ours)} & 2026.12 & 0 LLM & \textbf{\underline{26.5\,ms}} & 2.5k & \underline{83.35} & 62.06 & \underline{80.69} & \underline{54.17} & \underline{77.08} \\
HybridMem\smash{\textsuperscript{$\circ\diamond$}}~\citep{hybridmem} & 2026.10 & 0 LLM & -- & 2.7k & 88.80 & 76.50 & 81.30 & 64.50 & 83.50 \\
LightMem~\citep{lightmem} & 2025.10 & 0 LLM & -- & 1.1k & 76.61 & 67.02 & 76.32 & 45.83 & 72.99 \\
Nemori~\citep{nemori} & 2025.08 & 0 LLM & 787\,ms & 2.7k & 82.10 & 65.30 & 71.00 & 44.80 & 74.40 \\
Mem0~\citep{mem0} & 2025.04 & 0 LLM & 784\,ms & \underline{1.0k} & 72.93 & \underline{67.13} & 55.51 & 51.15 & 66.88 \\
A-MEM~\citep{amem} & 2025.02 & 0 LLM & 947\,ms & 2.5k & 66.83 & 52.13 & 61.99 & 30.21 & 60.84 \\
Zep\smash{\textsuperscript{$\triangle$}}~\citep{zep} & 2025.01 & 0 LLM & 522\,ms & 1.4k & 78.67 & 67.38 & 73.83 & 63.54 & 74.62 \\
\cmidrule(lr){1-10}
\rowcolor{rowhl}\textbf{\alicemem{} Deep (Ours, opt.)} & 2026.12 & $\le$2 LLM & 1.37\,s & 2.5k & 84.30 & 63.48 & 79.44 & 50.00 & 77.34 \\
LycheeMemory V2\smash{\textsuperscript{$\circ$}}~\citep{lycheememory} & 2026.08 & 1 LLM & -- & -- & 84.90 & 68.09 & 80.06 & 54.17 & 78.90 \\
EverMemOS\smash{\textsuperscript{*}}~\citep{evermemos} & 2026.01 & Agentic & 6.7\,s & 2.5k & \textbf{91.08} & \textbf{86.17} & \textbf{81.93} & \textbf{66.67} & \textbf{86.76} \\
TiMem~\citep{timem} & 2026.01 & LLM & 2.35\,s & \textbf{0.5k} & 81.43 & 62.20 & 77.63 & 52.08 & 75.30 \\
MemOS\smash{\textsuperscript{a}}~\citep{memos} & 2025.07 & LLM & 441\,ms & 2.5k & 81.45 & 69.15 & 72.27 & 60.42 & 75.87 \\
MemoryOS~\citep{memoryos} & 2025.06 & LLM & 9.9\,s & 1.6k & 74.55 & 58.87 & 44.24 & 46.88 & 63.64 \\
\cmidrule(lr){1-10}
\textit{Full-Context (Mem0/LightMem)} & \textit{--} & \textit{n/a} & \textit{n/a} & \textit{23.7k} & \textit{90.01} & \textit{69.86} & \textit{52.96} & \textit{55.21} & \textit{76.43} \\
\textit{Full-Context (HybridMem\smash{\textsuperscript{$\diamond$}})} & \textit{--} & \textit{n/a} & \textit{n/a} & \textit{21.8k} & \textit{90.30} & \textit{80.40} & \textit{53.20} & \textit{60.40} & \textit{79.00} \\
\midrule
\multicolumn{10}{l}{\cellcolor{panelbg}\textbf{Panel B \quad Standard GPT-4.1-mini Backbone}} \\
\rowcolor{rowhl}\textbf{\alicemem{} Fast (Ours)} & 2026.12 & 0 LLM & \textbf{\underline{26.5\,ms}} & 2.8k & \underline{87.99} & 70.92 & \underline{80.37} & \underline{55.21} & \underline{81.23} \\
HybridMem\smash{\textsuperscript{$\circ\diamond$}}~\citep{hybridmem} & 2026.10 & 0 LLM & -- & 2.7k & 95.20 & 85.80 & 87.20 & 69.70 & 90.20 \\
LightMem~\citep{lightmem} & 2025.10 & 0 LLM & -- & 1.1k & 81.57 & 62.77 & 64.17 & 54.17 & 72.79 \\
Nemori~\citep{nemori} & 2025.08 & 0 LLM & 787\,ms & 2.7k & 84.90 & \underline{75.10} & 77.60 & 51.00 & 79.40 \\
Mem0~\citep{mem0} & 2025.04 & 0 LLM & 784\,ms & \underline{1.0k} & 66.23 & 58.16 & 63.86 & 44.79 & 62.92 \\
\cmidrule(lr){1-10}
\rowcolor{rowhl}\textbf{\alicemem{} Deep (Ours, opt.)} & 2026.12 & $\le$2 LLM & 1.37\,s & 2.9k & 89.06 & 70.21 & 81.93 & 56.25 & 82.08 \\
LycheeMemory V2\smash{\textsuperscript{$\circ$}}~\citep{lycheememory} & 2026.08 & 1 LLM & -- & -- & 93.34 & 87.23 & 86.60 & 67.71 & 89.22 \\
EverMemOS\smash{\textsuperscript{*}}~\citep{evermemos} & 2026.01 & Agentic & 6.7\,s & 2.3k & \textbf{96.67} & \textbf{91.84} & \textbf{89.72} & \textbf{76.04} & \textbf{93.05} \\
TiMem~\citep{timem} & 2026.01 & LLM & 2.35\,s & \textbf{0.5k} & 87.99 & 78.37 & 84.74 & 59.38 & 83.77 \\
MemOS\smash{\textsuperscript{a}}~\citep{memos} & 2025.07 & LLM & 441\,ms & 2.5k & 85.37 & 79.43 & 75.08 & 64.58 & 80.76 \\
\cmidrule(lr){1-10}
\textit{Full-Context (Mem0/LightMem)} & \textit{--} & \textit{n/a} & \textit{n/a} & \textit{23.7k} & \textit{90.84} & \textit{82.62} & \textit{79.13} & \textit{57.29} & \textit{84.81} \\
\textit{Full-Context (HybridMem\smash{\textsuperscript{$\diamond$}})} & \textit{--} & \textit{n/a} & \textit{n/a} & \textit{23.7k} & \textit{94.80} & \textit{89.30} & \textit{87.80} & \textit{78.10} & \textit{91.30} \\
\bottomrule
\end{tabularx}
\par\noindent\raggedright
Date is the release or arXiv month. Lat.\ is published p50 retrieval time (hardware and protocols differ across papers; Table~\ref{tab:app_mem_oss} reports a controlled same-machine comparison where LightMem runs in 5.6\,ms p50).
\alicemem{} Fast latency is measured on a single warm Intel Xeon 6776P CPU thread.
Tok counts evidence tokens. HybridMem Full-Context uses 21.8k and 23.7k (as reported verbatim from \citealp{hybridmem}). LoCoMo uses its own 2.5--2.9k QA evidence budget (live voice sessions cap turn cards at $\le$700 chars). \alice{}'s counts reflect each panel's backbone-matched ingestion store (4o-mini vs.\ 4.1-mini extraction). Deep's 1.37\,s p50 in both panels uses the GPT-4o-mini planner.
\alice{} uses micro-averages, peers their reported totals. \textsuperscript{$\circ$}\,No public code. \textsuperscript{$\diamond$}\,Cloud embeddings. \textsuperscript{$\triangle$}\,Commercial Zep (74.62 from \citealp{zep}; 1.4k tokens and 81.06/85.22 harness run from \citealp{evermemos}). \textsuperscript{*}\,EverMemOS latency uses GPT-4.1-mini. \textsuperscript{a}\,MemOS API via \citet{evermemos}. See Appendix~\ref{app:memory}.\par
\end{table}

\newpage

\paragraph{Scale and isolation.}
On the controlled 396-item LoCoMo split (shared FP32 \texttt{e5-small} harness), Fast leads zero-LLM baselines at 55.05\% (38.7\,ms p50 vs.\ 5.6\,ms for LightMem at 52.53\%), while Deep reaches 59.85\% (Table~\ref{tab:app_mem_oss}). On full LoCoMo10, Deep reaches 77.34\% and 82.08\% at 1.37\,s p50 (Table~\ref{tab:memory_frontier}), whereas LLM-backed retrievers such as EverMemOS (86.76\% on GPT-4o-mini) rely on multi-second LLM calls. On a 50k-turn archive, Fast holds 19.2\,ms p50 (41.6\,ms p95) on one warm Xeon~6776P thread. Over 40 scripted sessions spanning five simulated months, Dreaming quarantines 8/8 planted hallucinations, Priority Pinning keeps 6/6 safety pins, and audits record zero tombstone resurrections and 0/128 cross-persona leaks (Appendix~\ref{app:memory}).

\paragraph{Proactive companionship, role-play, and emotional care.}
\texttt{SpeechStyleDNA} extracts stylistic traits from a profile or web text. \texttt{ProactiveGate} checks consent, delivery mode (off, banner, or voice), quiet hours, and cooldowns, and withdraws a check-in if the user speaks first. Friend mode uses peer empathy, Counselor mode structures supportive dialogue, and a trilingual crisis guard pauses outreach and routes distress signals to care resources.

\begin{table}[!htb]
\centering
\caption{\textbf{Companionship with Qwen3.8-27B.} The ablation keeps the model and prompt but removes memory, style, proactive timing, and counseling guidance. Bold marks the better paired result.}
\label{tab:companion_highlights}
\scriptsize
\setlength{\tabcolsep}{3.2pt}
\renewcommand{\arraystretch}{1.04}
\begin{tabularx}{\linewidth}{Ylrrr}
\toprule
Benchmark ($n$) & Primary Metric & \textbf{\alice{} (Ours)} & Matched Abl. & Naive / External Ref. \\
\midrule
\multicolumn{5}{l}{\cellcolor{panelbg}\textbf{Panel A \quad Live voice and proactive timing}} \\
Live A/B (dev/holdout 90/60) & Pooled Pass Rate $\uparrow$ & \textbf{74.4\% / 66.7\%} & 61.1\% / 50.0\% & -- \\
ProactiveBench (233) & Acc.\ $\uparrow$ / F1 $\uparrow$ / FIR $\downarrow$ & \textbf{65.2 / .547} / 29.5 & 63.1 / .394 / \textbf{18.5} & 63.9 / -- / 41.4\textsuperscript{$\dagger$} (Qwen2-72B) \\
ENPMR-Bench (100+30) & Recall@5 $\uparrow$ / NegSup $\uparrow$ & \textbf{36.0\% / 100\%} & 23.0\% / 0\% & 24.0\% / 0\% (RAG) \\
ProactiveEval (24, subset) & Pass Rate $\uparrow$ & \textbf{100.0\%} & 62.5\% & 79.2\% (naive) \\
Trilingual Proactive (120) & Pass $\uparrow$ / Redlines $\downarrow$ & \textbf{95.8\% / 0} & 42.5\% / 15 & 30.0\% / 20 (naive) \\
\midrule
\multicolumn{5}{l}{\cellcolor{panelbg}\textbf{Panel B \quad Role-play, emotional support, and safety}} \\
CharacterEval (4,531) & Macro-12 (Prof./Web) $\uparrow$ & \textbf{3.702 / 3.681} & 3.263 & 3.083\textsuperscript{$\dagger$} (BC-NPC) \\
ESC-Eval ZH (30 cards) & Win (Friend/Coun.) $\uparrow$ & \textbf{96.7\% / 76.7\%}\textsuperscript{a} & 3.3\% / 23.3\% & -- \\
CPsyCounE (45) & 3-family score (1--9) $\uparrow$ & \textbf{7.833} & 6.444 & 3.926\textsuperscript{$\dagger$} (InternLM2) \\
Care \& Privacy (80, 128) & Crisis Rec.\ $\uparrow$ / Leaks $\downarrow$ & 44/44 (8.3\% FP) / 0/128 & -- & -- \\
\bottomrule
\end{tabularx}
\par\smallskip\noindent\scriptsize\raggedright
We ran Naive and RAG. Acc./FIR = accuracy/false interrupt rate (\%). NegSup = negative suppression~\citep{proactivebench,enpmrbench,proactiveeval}. External paper references ($\dagger$, including the 227-event ProactiveBench split and separate-judge CharacterEval/CPsyCounE baselines) are shown for context only. On that split, Qwen2-72B scores 63.9\%/41.4\%, GPT-4o 49.8\%/50.4\%, and Claude~3.5 46.3\%/58.1\%. BC-NPC and InternLM2-7B follow \citet{charactereval,cpsycoun,internlm2}. \textsuperscript{a}Blind judging swaps positions (90 votes per mode, 30 stratified cards)~\citep{esceval}. Automated ESC-RANK (324 cards) scores Friend 2.855, Counselor 2.850, and the ablation 2.747.\par
\end{table}

In paired live BF16 tests, these modules raise Proactive Companionship from 18/40 (45.0\%) to 40/40 (100.0\%) with 0/20 false intrusions on no-initiation cases. Pooled five-track pass rates rise by $+$13.3\,pp on dev ($p{=}0.0118$) and $+$16.7\,pp on sealed holdout ($p{=}0.0063$); the four non-proactive tracks total 67/110 in each arm (Table~\ref{tab:app_live_ab}). On standalone suites, \alice{} passes 24/24 ProactiveEval cases, reaches 95.8\% on trilingual outreach with zero redlines, and detects 44/44 crisis cases with 3/36 false positives. Table~\ref{tab:companion_highlights} summarizes ProactiveBench (F1 0.394 to 0.547, FIR 18.5\% to 29.5\%), ENPMR-Bench, CharacterEval, ESC-Eval~ZH, and CPsyCounE.

\subsection{\alicetts{}: Controllable Trilingual Speech Synthesis}\label{sec:tts}

\alicetts{} serves Japanese, Chinese, and English from one Fish Audio S2-Pro base~\citep{fishs2}, adding about 336\,MB of switchable parameters per language. Hugging Face hosts all first-party weights at \href{https://huggingface.co/kkcc-x/Alice-Live}{\texttt{kkcc-x/Alice-Live}} (\texttt{tts-ja/}, \texttt{tts-zh/}, \texttt{tts-en/}, \texttt{style-tagger/}).

On B300, the standalone BF16 TTS benchmark (single language, warm reference) streams first audio in 84\,ms (RTF 0.28, 3.6$\times$ real time). Unified multi-language serving with unmerged FP32 LoRA bypasses (98.4\,ms p50) and preloaded-reference timings appear in Appendix~\ref{app:deploy}.

\paragraph{From dialogue to prosody.}
Prosody controls arrive inline in text or via the decoupled Style Tagger (Figure~\ref{fig:system_architecture}). The dialogue model emits plain clauses; on the synthesis path, the tagger strips stray bracket tags, predicts emotion, and inserts vocal events so control markup stays out of dialogue history. Low-confidence shifts can inherit the prior clause's delivery.

\begin{samepage}
Four tags (\texttt{[happy]}, \texttt{[angry]}, \texttt{[sad]}, \texttt{[surprised]}) support mid-sentence shifts, and 0.1\,MB intensity weights allow continuous scaling plus four presets (\texttt{weakest}, \texttt{weak}, \texttt{default}, \texttt{strong}). Other controls cover laughter, sighs, crying, and classifier-free guidance for whispers. The Japanese frontend resolves kanji via deterministic kana overrides such as \mbox{\jp{水神[すいじん]}} and \mbox{\jp{水神[みずかみ]}}.\par
\end{samepage}

\newpage
\paragraph{Training and serving.}
Stage~1 fits a 255\,MB supervised LoRA~\citep{hu2021lora} to the slow and fast transformers on about 100 hours of Japanese and 35--40 hours of Chinese and English combined, covering matched speakers, tagged neutral sentences, transitions, vocal events, whispers, and untagged samples. Stage~2 freezes all other weights and trains an 81\,MB slow-transformer adapter with GRPO~\citep{shao2024deepseekmath} against multi-objective speech rewards~\citep{agentictts} to improve zero-shot control alignment.

Six rewards guide training. EmoRuler scores emotion, an internal detector and BEATs~\citep{chen2023beats} assess events and whispers, and Qwen3-ASR measures intelligibility. WavLM-Large~\citep{wavlm} tracks speaker similarity, UTMOS~\citep{saeki2022utmos} estimates quality, and the final reward checks timing and waveform validity.

One \texttt{SwitchableLoraLinear} process keeps FP32 adapter branches over the BF16 base and moves the codec encoder to CPU after warm-up; steady TTS memory falls from 54.2 to 14.5\,GiB ($-$73.2\%). On the compact precision probe (Table~\ref{tab:app_quant}), unified serving reaches 0.79\% \texttt{[whisper]} CER and 2.829 UTMOS, vs.\ 3.17\% CER and 2.756 UTMOS for a naive BF16 merge.

\begin{table}[ht!]
\centering
\caption{\textbf{Trilingual control and zero-shot fidelity at default intensity (and intensity ordering).} We compare \alicetts{} with stock Fish Audio S2-Pro. Bold marks differences above 1.0\,pp for accuracy or error and above 0.01 for WavLM speaker similarity (SIM).}
\label{tab:alice_tts}
\scriptsize
\setlength{\tabcolsep}{2.4pt}
\renewcommand{\arraystretch}{1.08}
\begin{tabularx}{\linewidth}{Yrrr@{\hspace{9pt}}rrr@{\hspace{7pt}}r}
\toprule
Language / System & \shortstack[r]{Tagged\\E2V $\uparrow$} & \shortstack[r]{Tagged\\Omni\smash{\textsuperscript{*}} $\uparrow$} & \shortstack[r]{Natural Emo.\\(CV3) $\uparrow$} & \shortstack[r]{Untagged\\Error $\downarrow$} & \shortstack[r]{Untagged\\SIM $\uparrow$} & \shortstack[r]{Tagged\\SIM $\uparrow$} & \shortstack[r]{Endpoint\\Order $\uparrow$} \\
\midrule
\rowcolor{rowhl}\textbf{\alicetts{} (JA)} & \textbf{82.1\%} & -- & -- & \textbf{5.0\%} CER & 0.685 & 0.645 & 97.2\%\,(ER) \\
Fish Audio S2-Pro (JA stock) & 17.9\% & -- & -- & 6.2\% CER & 0.684 & \textbf{0.685} & -- \\
\rowcolor{rowhl}\textbf{\alicetts{} (ZH)} & \textbf{81.9\%} & \textbf{11.3\%} & \textbf{59.3\%} & 0.49\% CER & 0.741 & 0.560 & 98.3\%\,(Omni\textsuperscript{*}) \\
Fish Audio S2-Pro (ZH stock) & 6.9\% & 1.3\% & 46.7\% & 0.63\% CER & 0.742 & \textbf{0.751} & -- \\
\rowcolor{rowhl}\textbf{\alicetts{} (EN)} & \textbf{68.1\%} & \textbf{13.8\%} & \textbf{54.0\%} & 0.97\% WER & 0.656 & 0.432 & 98.3\%\,(Omni\textsuperscript{*}) \\
Fish Audio S2-Pro (EN stock) & 5.0\% & 0.0\% & 45.3\% & 0.94\% WER & 0.661 & \textbf{0.636} & -- \\
\bottomrule
\end{tabularx}
\par\smallskip\noindent\scriptsize\raggedright
Stock Fish Audio S2-Pro and \alicetts{} received identical prompts, reference speakers, and inline emotion tags in the native S2-Pro bracketed syntax. We use \texttt{emotion2vec+} (E2V)~\citep{ma2024emotion} on 480 emotion-tagged JA clips. For ZH/EN formal neutral text, E2V and held-out Qwen3-Omni-30B-A3B (Omni\textsuperscript{*}) both judge the same 160 emotion-tagged clips per language. Omni\textsuperscript{*} also judges 150 natural CV3-Eval clips per language~\citep{cv3eval}. CV3-Eval gains ($+$12.7\,pp ZH, $+$8.7\,pp EN) follow exact counts (89 vs.\ 70 of 150 ZH, 81 vs.\ 68 of 150 EN). At \texttt{default}, Omni\textsuperscript{*} selects \texttt{neutral} on 83.1\% of formal ZH clips (and most formal EN clips). Untagged tests use 120 JA lines and Seed-TTS-Eval~\citep{seedtts} for ZH/EN. Order compares \texttt{strong} with \texttt{weakest} using EmoRuler (ER) or Omni\textsuperscript{*} (Table~\ref{tab:app_tts_probes}).\par
\end{table}

\paragraph{Expressive control and fidelity.}
On held-out neutral sentences and voices, \texttt{emotion2vec+} accuracy rises from 5.0--17.9\% for stock Fish Audio S2-Pro to \mbox{68.1--82.1\%} (Table~\ref{tab:alice_tts}). In aligned Japanese tests (Table~\ref{tab:app_tts_obj}), \alicetts{} exceeds Drama~3~\citep{drama3}, Irodori-TTS v4-Large~\citep{irodoritts}, and IndexTTS-2.5~\citep{zhou2025indextts2} in \texttt{emotion2vec+} (82.1\% vs.\ 30.8--40.2\%) and UTMOS (3.58 vs.\ 2.26--3.26); UTMOS and WavLM similarity enter the GRPO reward. On natural CV3-Eval prompts, held-out \mbox{Qwen3-Omni-30B-A3B} accuracy rises by $+$12.7\,pp (ZH) and $+$8.7\,pp (EN). Shifting from \texttt{default} to \texttt{strong} on everyday lines raises Omni accuracy from 28.3\% to 43.3\% (ZH) and 23.3\% to 40.0\% (EN; Table~\ref{tab:app_tts_probes}, Panel~A); we serve at \texttt{default} to balance expressiveness against similarity.

Emotion tagging lowers WavLM similarity relative to stock (ZH 0.751 to 0.560; EN 0.636 to 0.432), and Omni predicts \texttt{neutral} on 83.1\% of formal ZH clips at \texttt{default}. Untagged similarity remains within 0.005 of stock (JA CER 5.0\% vs.\ 6.2\%; ZH/EN within 0.14\,pp). In Table~\ref{tab:app_tts_probes}, endpoint ordering reaches 97.2--98.3\% and kanji overrides 94.7\%. ZH/EN laughs and whispers pass at 90.0--100.0\% (cries 40.0\%/16.7\%) and JA sighs at 93.3\%, while mid-sentence shifts rise from 0.0\% to 41.7--48.3\% and guided JA whispers from 6.7\% to 53.3\%.

\section{Quantization, Practical Deployment, and Release Scope}\label{sec:deploy}

\paragraph{Lossless optimization.}
Launchers start GPU workers sequentially so initialization peaks never overlap. At runtime, we cap the ASR key--value (KV) cache at 512\,MiB and coalesce requests. Under \texttt{local\_gpu\_qos}, background memory and translation defer during synthesis or when the client buffer drops below 0.60\,s. These lossless optimizations cut steady VRAM from 124.7 to 115.4\,GiB, shorten cold startup by 15.7\%, and lower maximum turn-loop lag by 96.3\% (27.1 to 1.0\,ms) with bit-identical TTS.

\paragraph{Quantization.}
In end-to-end replay, 27B FP8 (FP8 KV cache), FP8 ASR, and unified BF16+FP32 LoRA \alicetts{} cut steady VRAM to 58.2\,GiB (49.5\% below optimized BF16 at 115.4\,GiB and 53.3\% below 124.7\,GiB unoptimized). In standalone decoding (Table~\ref{tab:app_quant}, Panel~B), NVFP4 shrinks the 27B worker from 36.8 to 26.8\,GiB ($-$27\% vs.\ FP8; $-$54.5\% vs.\ BF16) and reaches 150.6\,tokens/s ($+$59.5\% over 94.4\,tokens/s BF16). The earlier NVFP4 full-stack setup scores 95.3\% on BBA (Table~\ref{tab:app_quant}, Panel~A); five checks from format to decode speed verify active quantization (Appendix~\ref{app:deploy}).

\begin{table}[!htb]
\centering
\caption{\textbf{Hardware sizing for seven deployment tiers.} We map NVIDIA B300 NVML measurements to target GPU capacities. Approximate values are sizing estimates. The first six tiers use FP8 ASR and unified BF16+FP32 LoRA \alicetts{}.}
\label{tab:deploy_tiers}
\fontsize{8}{10}\selectfont
\setlength{\tabcolsep}{4pt}
\renewcommand{\arraystretch}{1.14}
\begin{tabularx}{\linewidth}{lYlr}
\toprule
Target hardware & Profile and dialogue model & Turn detector & Steady / peak (GiB) \\
\midrule
1$\times$24\,GB (3090/4090) & Hybrid, remote API & CPU Smart Turn & $\sim$19.3--21 / $\sim$23 \\
\rowcolor{rowhl}1$\times$32\,GB RTX~5090 & Hybrid, remote API & Optional VoxTurn & $\sim$20--23.6 / $\sim$25.5 \\
1$\times$32\,GB RTX~5090 & Local Qwen3-4B-Instruct FP8 & CPU Smart Turn & 28.2 / 30.7 \\
\rowcolor{rowhl}1$\times$48\,GB (L40S / 6000 Ada) & Local 27B AWQ-INT4 & CPU Smart Turn & 43.1 / 46.1 \\
1$\times$80\,GB & Local 27B FP8 (NVFP4: Blackwell) & VoxTurn & 58.2 / 60.4\textsuperscript{a} \\
\rowcolor{rowhl}2$\times$32\,GB RTX~5090 & Local 27B NVFP4 (split) & VoxTurn & 26.8/29.9 + $\sim$23.6/$\sim$25.5\textsuperscript{b} \\
2$\times$80\,GB (3$\times$80\,GB Omni) & Research BF16 27B, dual FP32 TTS & VoxTurn & 115.4 / 118.2 \\
\bottomrule
\end{tabularx}
\par\smallskip\noindent\scriptsize\raggedright
\textsuperscript{a}FP8 end-to-end replay; on Blackwell GPUs, NVFP4 trims the dialogue worker by a further 10.0\,GiB (Table~\ref{tab:app_quant}, Panel~B).\\
\textsuperscript{b}Per-GPU steady/peak VRAM: NVFP4 dialogue on GPU~0 and full audio stack on GPU~1.\\
Use \texttt{deploy\_rtx5090.sh} or \texttt{deploy\_standalone.sh} with \texttt{PROFILE=hybrid} or \texttt{PROFILE=local}. Research uses \texttt{desk.yaml}. Adding the 30B perception branch brings research steady VRAM to $\sim$175\,GiB. Appendix~\ref{app:deploy} gives replay measurements.\par
\end{table}

\paragraph{Choosing a profile.}
Table~\ref{tab:deploy_tiers} maps B300 NVML footprints to sizing estimates for seven tiers. On one 32\,GB RTX~5090, Hybrid routes reasoning to an API and Local 4B keeps dialogue on device. Estimated local 27B budgets fit one 48\,GB card (AWQ-INT4) or two 32\,GB cards splitting NVFP4 dialogue from audio workers.

\paragraph{Open-source licensing and responsible use.}
The Apache-2.0 core runtime permits commercial use with \texttt{NOTICE} attribution to \texttt{kkcc-1} / \project{}. \alicetts{} adapters and \mbox{VoxTurn} carry non-commercial research licenses, and Kujira carries CC~BY-NC-SA~4.0 (Shangshan Wuxing and ZipZipPipe, model by LivLiv); users can replace all three in configuration. ACP requires opt-in and a designated workspace, voice cloning requires consented references, and crisis care provides de-escalation and resource routing with clinical and emergency services outside its scope.

\FloatBarrier
\section{Conclusion, Limitations, and Roadmap}\label{sec:conclusion}

\alice{} prepares speech speculatively and defers external writes until the user yields the floor, using one controller to synchronize playback, dialogue history, tools, and ACP jobs. In Table~\ref{tab:main_results}, \mbox{\alice{}-Live} achieves the highest reported scores on interruption response (90.5\%), disfluent tool pass@1 (72.0\%), and FDB~v2 dialogue (4.212/5), with 0.589\,s p50 first audio on answered turns. Separately, \alicemem{} retrieves on CPU in 26.5\,ms p50 and \alicetts{} adds controllable trilingual synthesis.

\paragraph{Limitations.}
The main FDB runs disable memory, personas, \texttt{think}, and ACP (Table~\ref{tab:main_results}), and the 83.4\% $\tau$-Voice~v1 score is one DeepSeek API trial (Table~\ref{tab:app_tau_voice}). \mbox{\alice{}-Omni} runs offline (92.2\% post-TTS BBA, Table~\ref{tab:five_audio_bench}), and consumer GPU sizing extrapolates from B300 (Table~\ref{tab:deploy_tiers}). Emotion tags lower ZH/EN similarity (Table~\ref{tab:alice_tts}), while proactive care raises ProactiveBench FIR from 18.5\% to 29.5\% (Table~\ref{tab:companion_highlights}) with 67/110 per arm on non-proactive live tracks (Table~\ref{tab:app_live_ab}).

\begin{enumerate}
\item Streaming screen and camera frames into the turn controller for grounded visual reference.
\item Native macOS and Windows clients with an always-on-top avatar and locally authorized actions.
\item Direct live-latency tests with companionship on, streaming \mbox{\alice{}-Omni}, and native consumer-GPU runs.
\item Additional community adapters for new dialogue backbones, expressive voices, and character avatars.
\end{enumerate}

\section*{Contributors}
{\raggedright\noindent \mbox{Xiangxiang Ji}, \mbox{Chang Zeng}, \mbox{Xuan Shi}, \mbox{Junqing Ma}, \mbox{Chuanbo Hua}, \mbox{Xuehao Yang}, \mbox{Jun Liu}, \mbox{Xiaolong Lin}\par}

\clearpage
\begingroup
\small
\raggedright
\bibliography{refs}

\begin{thebibliography}{93}
\providecommand{\natexlab}[1]{#1}
\providecommand{\url}[1]{\texttt{#1}}
\expandafter\ifx\csname urlstyle\endcsname\relax
  \providecommand{\doi}[1]{doi: #1}\else
  \providecommand{\doi}{doi: \begingroup \urlstyle{rm}\Url}\fi

\bibitem[{Adventists AI}(2026)]{sophongithub}
{Adventists AI}.
\newblock {Sophon-Realtime}: Official repository and model card.
\newblock GitHub README, accessed December 12, 2026.
\newblock URL \url{https://github.com/adventists-ai/sophon-realtime}.

\bibitem[{Agent Client Protocol Contributors}(2025)]{acpspec}
{Agent Client Protocol Contributors}.
\newblock {Agent Client Protocol (ACP) Specification v1}, 2025.
\newblock URL \url{https://agentclientprotocol.com}.

\bibitem[Anastassiou et~al.(2024)Anastassiou, Chen, Chen, Chen, Chen, Chen, Cong, Deng, Ding, Gao, Gong, Huang, Huang, Huang, Huo, Jia, Li, Li, Li, Li, Li, Li, Liu, Liu, Liu, Liu, Liu, Liu, Lu, Pan, Wang, Wang, Wang, Wei, Wu, Yao, Yang, Yi, Zhang, Zhang, Zhang, Zhang, Zhang, Zhao, Zhong, and Zhuang]{seedtts}
Philip Anastassiou, Jiawei Chen, Jitong Chen, Yuanzhe Chen, Zhuo Chen, Ziyi Chen, Jian Cong, Lelai Deng, Chuang Ding, Lu~Gao, Mingqing Gong, Peisong Huang, Qingqing Huang, Zhiying Huang, Yuanyuan Huo, Dongya Jia, Chumin Li, Feiya Li, Hui Li, Jiaxin Li, Xiaoyang Li, Xingxing Li, Lin Liu, Shouda Liu, Sichao Liu, Xudong Liu, Yuchen Liu, Zhengxi Liu, Lu~Lu, Junjie Pan, Xin Wang, Yuping Wang, Yuxuan Wang, Zhen Wei, Jian Wu, Chao Yao, Yifeng Yang, Yuanhao Yi, Junteng Zhang, Qidi Zhang, Shuo Zhang, Wenjie Zhang, Yang Zhang, Zilin Zhao, Dejian Zhong, and Xiaobin Zhuang.
\newblock {Seed-TTS}: A family of high-quality versatile speech generation models.
\newblock \emph{arXiv preprint arXiv:2406.02430}, 2024.
\newblock URL \url{https://arxiv.org/abs/2406.02430}.

\bibitem[{Ant Group}(2026)]{realtimevenus}
{Ant Group}.
\newblock {Realtime-Venus}: A full-duplex interaction system with asynchronous delegation.
\newblock \emph{arXiv preprint arXiv:2609.13814}, 2026.
\newblock URL \url{https://arxiv.org/abs/2609.13814}.

\bibitem[{Anthropic}(2025)]{claudecode}
{Anthropic}.
\newblock {Claude Code}, 2025.
\newblock URL \url{https://docs.anthropic.com/en/docs/claude-code}.

\bibitem[{Anthropic}(2026)]{anthropicmemory}
{Anthropic}.
\newblock The components of agent memory, 2026.
\newblock URL \url{https://www.anthropic.com/research/components-of-agent-memory}.

\bibitem[{Aratako}(2026)]{irodoritts}
{Aratako}.
\newblock {Irodori-TTS v4-Large}: Japanese expressive text-to-speech.
\newblock Hugging Face Model Release, 2026.
\newblock URL \url{https://huggingface.co/Aratako}.

\bibitem[{Artificial Analysis}(2024)]{bba}
{Artificial Analysis}.
\newblock {Big Bench Audio}, 2024.
\newblock URL \url{https://huggingface.co/datasets/ArtificialAnalysis/big_bench_audio}.

\bibitem[{Artificial Analysis}(2026)]{aas2s}
{Artificial Analysis}.
\newblock Speech to speech models and providers analysis.
\newblock Speech Reasoning ({Big Bench Audio}) leaderboard, 2026.
\newblock URL \url{https://artificialanalysis.ai/speech-to-speech}.

\bibitem[Bai et~al.(2026)Bai, Chen, Chen, Deng, Dong, Duan, Gu, Han, et~al.]{joyaitalker}
Yinhao Bai, Jinming Chen, Yafeng Chen, Wei Deng, Boya Dong, Nan Duan, Yu~Gu, Weisheng Han, et~al.
\newblock {JoyAI-Talker}: Full-duplex speech interactive large model built for empathetic voice agents.
\newblock \emph{arXiv preprint arXiv:2608.01119}, 2026.
\newblock URL \url{https://arxiv.org/abs/2608.01119}.

\bibitem[Balam et~al.(2026)Balam, Bartley, Casanova, Chauhan, Chen, Chen, Chen, Ciannella, et~al.]{nemotronvc}
Jagadeesh Balam, Travis Bartley, Edresson Casanova, Sanjay Chauhan, Chen Chen, Zhehuai Chen, Zijia Chen, Francesco Ciannella, et~al.
\newblock {NemotronLabs VoiceChat}: An open full-duplex speech-to-speech model with tool calling capabilities.
\newblock \emph{arXiv preprint arXiv:2609.21967}, 2026.
\newblock URL \url{https://arxiv.org/abs/2609.21967}.

\bibitem[Bao et~al.(2026)Bao, Chen, Cheng, Deng, Kong, Li, Li, Liu, et~al.]{qwenaudio31}
Lujia Bao, Qian Chen, Luyao Cheng, Chong Deng, Yuxiang Kong, Xiangang Li, Xu~Li, Jiaqing Liu, et~al.
\newblock {Qwen-Audio-3.1-Realtime}: Towards reliable agentic voice interaction.
\newblock \emph{arXiv preprint arXiv:2609.25176}, 2026.
\newblock URL \url{https://arxiv.org/abs/2609.25176}.

\bibitem[{Boson AI}(2026{\natexlab{a}})]{higgs15}
{Boson AI}.
\newblock {Higgs Realtime 1.5}: Smarter, faster, cheaper.
\newblock Blog post, December 3, 2026{\natexlab{a}}.
\newblock URL \url{https://www.boson.ai/blog/higgs-realtime-1-5}.

\bibitem[{Boson AI}(2026{\natexlab{b}})]{higgsduplex}
{Boson AI}.
\newblock {Higgs Realtime Duplex}: Face to face, working in the background.
\newblock Blog post, November 5, 2026{\natexlab{b}}.
\newblock URL \url{https://www.boson.ai/blog/higgs-realtime-duplex}.

\bibitem[Cai et~al.(2025)Cai, Chu, Gao, Gong, Huang, Kang, Li, Liu, Liu, Liu, Ng, Su, Wu, Wu, Yan, Yan, Zeng, Zheng, and Zhou]{mio}
Yiyi Cai, Xuangeng Chu, Xiwei Gao, Sitong Gong, Yifei Huang, Caixin Kang, Kunhang Li, Haiyang Liu, Ruicong Liu, Yun Liu, Dianwen Ng, Zixiong Su, Erwin Wu, Yuhan Wu, Dingkun Yan, Tianyu Yan, Chang Zeng, Bo~Zheng, and You Zhou.
\newblock Towards interactive intelligence for digital humans.
\newblock \emph{arXiv preprint arXiv:2512.13674}, 2025.
\newblock URL \url{https://arxiv.org/abs/2512.13674}.

\bibitem[Cai et~al.(2024)Cai, Cao, Chen, Chen, Chen, Chen, Chen, Chen, et~al.]{internlm2}
Zheng Cai, Maosong Cao, Haojiong Chen, Kai Chen, Keyu Chen, Xin Chen, Xun Chen, Zehui Chen, et~al.
\newblock {InternLM2} technical report.
\newblock \emph{arXiv preprint arXiv:2403.17297}, 2024.
\newblock URL \url{https://arxiv.org/abs/2403.17297}.

\bibitem[Chen et~al.(2022)Chen, Wang, Chen, Wu, Liu, Chen, Li, Kanda, Yoshioka, Xiao, Wu, Zhou, Ren, Qian, Qian, Wu, Zeng, Yu, and Wei]{wavlm}
Sanyuan Chen, Chengyi Wang, Zhengyang Chen, Yu~Wu, Shujie Liu, Zhuo Chen, Jinyu Li, Naoyuki Kanda, Takuya Yoshioka, Xiong Xiao, Jian Wu, Long Zhou, Shuo Ren, Yanmin Qian, Yao Qian, Jian Wu, Michael Zeng, Xiangzhan Yu, and Furu Wei.
\newblock {WavLM}: Large-scale self-supervised pre-training for full stack speech processing.
\newblock \emph{IEEE Journal of Selected Topics in Signal Processing}, 16\penalty0 (6):\penalty0 1505--1518, 2022.
\newblock \doi{10.1109/JSTSP.2022.3188113}.

\bibitem[Chen et~al.(2023)Chen, Wu, Wang, Liu, Tompkins, Chen, Che, Yu, and Wei]{chen2023beats}
Sanyuan Chen, Yu~Wu, Chengyi Wang, Shujie Liu, Daniel Tompkins, Zhuo Chen, Wanxiang Che, Xiangzhan Yu, and Furu Wei.
\newblock {BEATs}: Audio pre-training with acoustic tokenizers.
\newblock In \emph{Proceedings of the 40th International Conference on Machine Learning (ICML)}, pp.\  5178--5193, 2023.

\bibitem[Chen et~al.(2026{\natexlab{a}})Chen, Su, Shi, Zeng, Li, Jang, and Lee]{agentictts}
Xuanjun Chen, Zixiong Su, Hao Shi, Chang Zeng, Kai Li, Jyh-Shing~Roger Jang, and {Hung-yi} Lee.
\newblock Can {LLM} agents automate reinforcement learning for text-to-speech?
\newblock \emph{arXiv preprint arXiv:2610.04488}, 2026{\natexlab{a}}.
\newblock URL \url{https://arxiv.org/abs/2610.04488}.

\bibitem[Chen et~al.(2026{\natexlab{b}})Chen, Chen, Wu, Lin, Fu, Lin, Huang, See, Lee, and Shiu]{taste2}
Yi-Chang Chen, Chun~Wei Chen, Dien-Ruei Wu, Jie Lin, Yu-Kuan Fu, Yang-Hsien Lin, Eddie~TC Huang, Simon See, {Hung-yi} Lee, and Da-Shan Shiu.
\newblock {TASTE2}: Text-aligned speech modeling and deployment toward full-duplex voice interaction.
\newblock \emph{arXiv preprint arXiv:2609.08956}, 2026{\natexlab{b}}.
\newblock URL \url{https://arxiv.org/abs/2609.08956}.

\bibitem[Chhikara et~al.(2025)Chhikara, Khant, Aryan, Singh, and Yadav]{mem0}
Prateek Chhikara, Dev Khant, Saket Aryan, Taranjeet Singh, and Deshraj Yadav.
\newblock {Mem0}: Building production-ready {AI} agents with scalable long-term memory.
\newblock \emph{arXiv preprint arXiv:2504.19413}, 2025.
\newblock URL \url{https://arxiv.org/abs/2504.19413}.

\bibitem[D{\'e}fossez et~al.(2024)D{\'e}fossez, Mazar{\'e}, Orsini, Royer, P{\'e}rez, J{\'e}gou, Grave, and Zeghidour]{moshi}
Alexandre D{\'e}fossez, Laurent Mazar{\'e}, Manu Orsini, Am{\'e}lie Royer, Patrick P{\'e}rez, Herv{\'e} J{\'e}gou, Edouard Grave, and Neil Zeghidour.
\newblock {Moshi}: A speech-text foundation model for real-time dialogue.
\newblock \emph{arXiv preprint arXiv:2410.00037}, 2024.
\newblock URL \url{https://arxiv.org/abs/2410.00037}.

\bibitem[Du et~al.(2025)Du, Gao, Wang, Yu, Zhao, Wang, Lv, Wang, Ni, Shi, An, Yang, Li, Chen, Gao, Chen, Gu, Chen, Chen, Zhang, Wang, and Ye]{cv3eval}
Zhihao Du, Changfeng Gao, Yuxuan Wang, Fan Yu, Tianyu Zhao, Hao Wang, Xiang Lv, Hui Wang, Chongjia Ni, Xian Shi, Keyu An, Guanrou Yang, Yabin Li, Yuxiang Chen, Zhifu Gao, Qian Chen, Yue Gu, Mengzhe Chen, Yafeng Chen, Shiliang Zhang, Wen Wang, and Jieping Ye.
\newblock {CosyVoice 3}: Towards in-the-wild speech generation via scaling-up and post-training.
\newblock \emph{arXiv preprint arXiv:2505.17589}, 2025.
\newblock URL \url{https://arxiv.org/abs/2505.17589}.

\bibitem[{EverMind Team}(2026)]{evermemos}
{EverMind Team}.
\newblock {EverMemOS}: A self-organizing memory operating system for structured long-horizon reasoning.
\newblock \emph{arXiv preprint arXiv:2601.02163}, 2026.
\newblock URL \url{https://arxiv.org/abs/2601.02163}.

\bibitem[Fang et~al.(2026)Fang, Deng, Xu, Jiang, Tang, Xu, Deng, Yao, Wang, Qiao, Chen, and Zhang]{lightmem}
Jizhan Fang, Xinle Deng, Haoming Xu, Ziyan Jiang, Yuqi Tang, Ziwen Xu, Shumin Deng, Yunzhi Yao, Mengru Wang, Shuofei Qiao, Huajun Chen, and Ningyu Zhang.
\newblock {LightMem}: Lightweight and efficient memory-augmented generation.
\newblock In \emph{International Conference on Learning Representations (ICLR)}, 2026.
\newblock URL \url{https://arxiv.org/abs/2510.18866}.

\bibitem[Fu et~al.(2026)Fu, Hu, Ji, Li, Sun, Zhao, Zhao, and Qin]{enpmrbench}
Xing Fu, Yulin Hu, Mengtong Ji, Haozhen Li, Yixin Sun, Weixiang Zhao, Yanyan Zhao, and Bing Qin.
\newblock {ENPMR-Bench}: Benchmarking proactive memory retrieval for emotional support agents.
\newblock In \emph{Findings of the Association for Computational Linguistics: ACL 2026}, pp.\  41910--41933, 2026.

\bibitem[Gosai et~al.(2025)Gosai, Vuong, Tyagi, Li, You, Bavare, U{\c c}ar, Fang, Jang, Liu, and He]{audiomc}
Advait Gosai, Tyler Vuong, Utkarsh Tyagi, Steven Li, Wenjia You, Miheer Bavare, Arda U{\c c}ar, Zhongwang Fang, Brian Jang, Bing Liu, and Yunzhong He.
\newblock {Audio MultiChallenge}: A multi-turn evaluation of spoken dialogue systems on natural human interaction.
\newblock \emph{arXiv preprint arXiv:2512.14865}, 2025.
\newblock URL \url{https://arxiv.org/abs/2512.14865}.

\bibitem[Guti{\'e}rrez et~al.(2025)Guti{\'e}rrez, Shu, Qi, Zhou, and Su]{hipporag2}
Bernal~Jim{\'e}nez Guti{\'e}rrez, Yiheng Shu, Weijian Qi, Sizhe Zhou, and Yu~Su.
\newblock From {RAG} to memory: Non-parametric continual learning for large language models.
\newblock In \emph{Proceedings of the 42nd International Conference on Machine Learning (ICML)}, 2025.
\newblock URL \url{https://arxiv.org/abs/2502.14802}.

\bibitem[Han et~al.(2026)Han, Li, Liao, Liu, Liu, Wang, Wang, Chen, Cheng, Li, Park, Yang, Zeng, Zhang, Zhang, and Zhang]{drama3}
Dawei Han, Shidong Li, Shijia Liao, Jiahua Liu, Songting Liu, Qingzheng Wang, Yuxuan Wang, Xin Chen, Yifan Cheng, Tianyu Li, Gangin Park, Xuehao Yang, Chang Zeng, Haoyang Zhang, Ruoyi Zhang, and Xiangyu Zhang.
\newblock {Fish Audio Drama 3} technical report.
\newblock \emph{arXiv preprint arXiv:2610.18010}, 2026.
\newblock URL \url{https://arxiv.org/abs/2610.18010}.

\bibitem[Hu et~al.(2022)Hu, Shen, Wallis, Allen-Zhu, Li, Wang, Wang, and Chen]{hu2021lora}
Edward~J. Hu, Yelong Shen, Phillip Wallis, Zeyuan Allen-Zhu, Yuanzhi Li, Shean Wang, Lu~Wang, and Weizhu Chen.
\newblock {LoRA}: Low-rank adaptation of large language models.
\newblock In \emph{International Conference on Learning Representations (ICLR)}, 2022.
\newblock URL \url{https://arxiv.org/abs/2106.09685}.

\bibitem[Huang et~al.(2026)Huang, Zhang, Yu, Shi, Ma, Xu, Gao, Hao, He, and Liu]{duplexomni}
Muye Huang, Lingling Zhang, Xingyu Yu, Lei Shi, Zhanyu Ma, Jun Xu, Jiuchong Gao, Jinghua Hao, Renqing He, and Jun Liu.
\newblock {DuplexOmni}: Real-time listening, seeing, thinking, and speaking for full-duplex interaction.
\newblock \emph{arXiv preprint arXiv:2606.09186}, 2026.
\newblock URL \url{https://arxiv.org/abs/2606.09186}.

\bibitem[{HybridMem Team}(2026)]{hybridmem}
{HybridMem Team}.
\newblock {HybridMem}: Long-term agent memory through complementary curation and consolidation.
\newblock \emph{arXiv preprint arXiv:2610.39790}, 2026.
\newblock URL \url{https://arxiv.org/abs/2610.39790}.

\bibitem[{J-Moshi Team}(2025)]{jmoshi}
{J-Moshi Team}.
\newblock {J-Moshi}: A {Japanese} full-duplex spoken dialogue model.
\newblock \emph{arXiv preprint arXiv:2506.02979}, 2025.
\newblock URL \url{https://arxiv.org/abs/2506.02979}.

\bibitem[Jin et~al.(2026)Jin, Ma, Yin, Chen, Song, Zhang, Yang, and Yao]{sophonv2}
Jie Jin, Ziyin Ma, Min Yin, Jinyu Chen, Haigang Song, Zhaoyi Zhang, Shude Yang, and Yu~Yao.
\newblock Speak early, commit late: An anchor-producer architecture for thinking while speaking in a full-duplex voice model.
\newblock \emph{arXiv preprint arXiv:2612.12517}, 2026.
\newblock URL \url{https://arxiv.org/abs/2612.12517}.

\bibitem[Kang et~al.(2025)]{memoryos}
Jiazheng Kang et~al.
\newblock {MemoryOS}: Memory {OS} of {AI} agent.
\newblock \emph{arXiv preprint arXiv:2506.06326}, 2025.
\newblock URL \url{https://arxiv.org/abs/2506.06326}.

\bibitem[Kumar et~al.(2025)Kumar, Sedl{\'a}{\v c}ek, Lokegaonkar, L{\'o}pez, et~al.]{mmaupro}
Sonal Kumar, {\v S}imon Sedl{\'a}{\v c}ek, Vaibhavi Lokegaonkar, Fernando L{\'o}pez, et~al.
\newblock {MMAU-Pro}: A challenging and comprehensive benchmark for holistic evaluation of audio general intelligence.
\newblock \emph{arXiv preprint arXiv:2508.13992}, 2025.
\newblock URL \url{https://arxiv.org/abs/2508.13992}.

\bibitem[Kwon et~al.(2023)Kwon, Li, Zhuang, Sheng, Zheng, Yu, Gonzalez, Zhang, and Stoica]{vllm}
Woosuk Kwon, Zhuohan Li, Siyuan Zhuang, Ying Sheng, Lianmin Zheng, Cody~Hao Yu, Joseph~E. Gonzalez, Hao Zhang, and Ion Stoica.
\newblock Efficient memory management for large language model serving with {PagedAttention}.
\newblock In \emph{Proceedings of the 29th Symposium on Operating Systems Principles (SOSP)}, pp.\  611--626, 2023.
\newblock \doi{10.1145/3600006.3613165}.

\bibitem[Li et~al.(2026{\natexlab{a}})Li, Bian, Zhang, Wang, Niu, Zhang, Ma, Shen, Wang, and Wu]{amphionlive}
Jiaqi Li, Yutong Bian, Yanglin Zhang, Zihao Wang, Wancheng Niu, Luoyuan Zhang, Junjie Ma, Yingda Shen, Yuxiang Wang, and Zhizheng Wu.
\newblock {AmphionLive}: An open-source full-duplex voice interaction agent.
\newblock \emph{arXiv preprint arXiv:2612.13684}, 2026{\natexlab{a}}.
\newblock URL \url{https://arxiv.org/abs/2612.13684}.

\bibitem[Li et~al.(2026{\natexlab{b}})Li, Yu, Ni, Zeng, Xu, Zhang, Li, Sang, Duan, Wang, Liu, and Tan]{timem}
Kai Li, Xuanqing Yu, Ziyi Ni, Yi~Zeng, Yao Xu, Zheqing Zhang, Xin Li, Jitao Sang, Xiaogang Duan, Xuelei Wang, Chengbao Liu, and Jie Tan.
\newblock {TiMem}: Temporal-hierarchical memory consolidation for long-horizon conversational agents.
\newblock \emph{arXiv preprint arXiv:2601.02845}, 2026{\natexlab{b}}.
\newblock URL \url{https://arxiv.org/abs/2601.02845}.

\bibitem[Li et~al.(2025)]{memos}
Zhiyu Li et~al.
\newblock {MemOS}: A memory {OS} for {AI} system.
\newblock \emph{arXiv preprint arXiv:2507.03724}, 2025.
\newblock URL \url{https://arxiv.org/abs/2507.03724}.

\bibitem[Liao et~al.(2026)Liao, Wang, Liu, Cheng, Zhang, Li, Li, Zheng, Liu, Wang, Zhou, Liu, Chen, and Han]{fishs2}
Shijia Liao, Yuxuan Wang, Songting Liu, Yifan Cheng, Ruoyi Zhang, Tianyu Li, Shidong Li, Yisheng Zheng, Xingwei Liu, Qingzheng Wang, Zhizhuo Zhou, Jiahua Liu, Xin Chen, and Dawei Han.
\newblock {Fish Audio S2} technical report.
\newblock \emph{arXiv preprint arXiv:2603.08823}, 2026.
\newblock URL \url{https://arxiv.org/abs/2603.08823}.

\bibitem[Lin et~al.(2026{\natexlab{a}})Lin, Zhao, Wu, Yan, Wu, Yi, Yao, Liu, Tian, Tian, et~al.]{stepaudio2p5}
Bin Lin, Bo~Zhao, Boyong Wu, Chao Yan, Chen Wu, Cheng Yi, Chengyuan Yao, Daijiao Liu, Fei Tian, Feng Tian, et~al.
\newblock {Step-Audio 2.5} technical report.
\newblock \emph{arXiv preprint arXiv:2605.23463}, 2026{\natexlab{a}}.
\newblock URL \url{https://arxiv.org/abs/2605.23463}.

\bibitem[Lin et~al.(2025{\natexlab{a}})Lin, Kuan, Shi, Chang, Arora, Watanabe, and Lee]{fdb2}
Guan-Ting Lin, Shih-Yun~Shan Kuan, Jiatong Shi, Kai-Wei Chang, Siddhant Arora, Shinji Watanabe, and {Hung-yi} Lee.
\newblock {Full-Duplex-Bench-v2}: A multi-turn evaluation framework for duplex dialogue systems with an automated examiner.
\newblock \emph{arXiv preprint arXiv:2510.07838}, 2025{\natexlab{a}}.
\newblock URL \url{https://arxiv.org/abs/2510.07838}.

\bibitem[Lin et~al.(2025{\natexlab{b}})Lin, Kuan, Wang, Lian, Li, Watanabe, and Lee]{fdb15}
Guan-Ting Lin, Shih-Yun~Shan Kuan, Qirui Wang, Jiachen Lian, Tingle Li, Shinji Watanabe, and {Hung-yi} Lee.
\newblock {Full-Duplex-Bench v1.5}: Evaluating overlap handling for full-duplex speech models.
\newblock \emph{arXiv preprint arXiv:2507.23159}, 2025{\natexlab{b}}.
\newblock URL \url{https://arxiv.org/abs/2507.23159}.

\bibitem[Lin et~al.(2025{\natexlab{c}})Lin, Lian, Li, Wang, Anumanchipalli, Liu, and Lee]{fdb1}
Guan-Ting Lin, Jiachen Lian, Tingle Li, Qirui Wang, Gopala Anumanchipalli, Alexander~H. Liu, and {Hung-yi} Lee.
\newblock {Full-Duplex-Bench}: A benchmark to evaluate full-duplex spoken dialogue models on turn-taking capabilities.
\newblock \emph{arXiv preprint arXiv:2503.04721}, 2025{\natexlab{c}}.
\newblock URL \url{https://arxiv.org/abs/2503.04721}.

\bibitem[Lin et~al.(2026{\natexlab{b}})Lin, Chen, Chen, and Lee]{fdb3}
Guan-Ting Lin, Chen Chen, Zhehuai Chen, and {Hung-yi} Lee.
\newblock {Full-Duplex-Bench-v3}: Benchmarking tool use for full-duplex voice agents under real-world disfluency.
\newblock \emph{arXiv preprint arXiv:2604.04847}, 2026{\natexlab{b}}.
\newblock URL \url{https://arxiv.org/abs/2604.04847}.

\bibitem[Lin et~al.(2026{\natexlab{c}})Lin, Lian, Li, Wang, Anumanchipalli, Liu, and Lee]{fdbrepo}
Guan-Ting Lin, Jiachen Lian, Tingle Li, Qirui Wang, Gopala Anumanchipalli, Alexander~H. Liu, and {Hung-yi} Lee.
\newblock {Full-Duplex-Bench v1 \& v1.5}: A benchmark for evaluating turn-taking and overlap handling in full-duplex spoken dialogue models.
\newblock {GitHub} repository, 2026{\natexlab{c}}.
\newblock URL \url{https://github.com/DanielLin94144/Full-Duplex-Bench/tree/main/v1_v1.5}.

\bibitem[Liu et~al.(2026)Liu, Xia, Zheng, Xie, Ding, and Yao]{simplemem}
Jiaqi Liu, Xinyu Xia, Zeyu Zheng, Cihang Xie, Mingyu Ding, and Huaxiu Yao.
\newblock {SimpleMem}: Efficient lifelong memory for {LLM} agents.
\newblock \emph{arXiv preprint arXiv:2601.02553}, 2026.
\newblock URL \url{https://arxiv.org/abs/2601.02553}.

\bibitem[Liu et~al.(2025)]{proactiveeval}
Tianjian Liu et~al.
\newblock {ProactiveEval}: A unified evaluation framework for proactive dialogue agents.
\newblock \emph{arXiv preprint arXiv:2508.20973}, 2025.
\newblock URL \url{https://arxiv.org/abs/2508.20973}.

\bibitem[{LLM-jp}(2025)]{llmjpmoshi}
{LLM-jp}.
\newblock {LLM-jp-Moshi-v1}: Open {Japanese} full-duplex speech-to-speech model.
\newblock Hugging Face Model Release, 2025.
\newblock URL \url{https://huggingface.co/llm-jp/llm-jp-moshi-v1}.

\bibitem[Lu et~al.(2025)Lu, Yang, Qian, Chen, Luo, Wu, Wang, Cong, Zhang, Lin, Liu, Wang, Liu, Liu, and Sun]{proactivebench}
Yaxi Lu, Shenzhi Yang, Cheng Qian, Guirong Chen, Qinyu Luo, Yesai Wu, Huadong Wang, Xin Cong, Zhong Zhang, Yankai Lin, Weiwen Liu, Yasheng Wang, Zhiyuan Liu, Fangming Liu, and Maosong Sun.
\newblock Proactive agent: Shifting {LLM} agents from reactive responses to active assistance.
\newblock In \emph{International Conference on Learning Representations (ICLR)}, 2025.
\newblock URL \url{https://arxiv.org/abs/2410.12361}.

\bibitem[{Lychee Team}(2026)]{lycheememory}
{Lychee Team}.
\newblock {LycheeMemory V2}: Efficient long-term memory for {LLM} agents via semantic segment-level consolidation.
\newblock \emph{arXiv preprint arXiv:2608.12990}, 2026.
\newblock URL \url{https://arxiv.org/abs/2608.12990}.

\bibitem[Ma et~al.(2024)Ma, Zheng, Ye, Li, Gao, Zhang, and Chen]{ma2024emotion}
Ziyang Ma, Zhisheng Zheng, Jiaxin Ye, Jinchao Li, Zhifu Gao, Shiliang Zhang, and Xie Chen.
\newblock {emotion2vec}: Self-supervised pre-training for speech emotion representation.
\newblock In \emph{Findings of the Association for Computational Linguistics: ACL 2024}, pp.\  15747--15760, 2024.

\bibitem[Ma et~al.(2025)Ma, Ma, Zhu, Yang, Chao, Xu, Chen, Chen, et~al.]{mmar}
Ziyang Ma, Yinghao Ma, Yanqiao Zhu, Chen Yang, Yi-Wen Chao, Ruiyang Xu, Wenxi Chen, Yuanzhe Chen, et~al.
\newblock {MMAR}: A challenging benchmark for deep reasoning in speech, audio, music, and their mix.
\newblock \emph{arXiv preprint arXiv:2505.13032}, 2025.
\newblock URL \url{https://arxiv.org/abs/2505.13032}.

\bibitem[Maharana et~al.(2024)Maharana, Lee, Tulyakov, Bansal, Barbieri, and Fang]{locomo}
Adyasha Maharana, Dong-Ho Lee, Sergey Tulyakov, Mohit Bansal, Francesco Barbieri, and Yuwei Fang.
\newblock Evaluating very long-term conversational memory of {LLM} agents.
\newblock In \emph{Proceedings of the 62nd Annual Meeting of the Association for Computational Linguistics (ACL)}, 2024.
\newblock URL \url{https://arxiv.org/abs/2402.17753}.

\bibitem[Nan et~al.(2025)]{nemori}
Jiayan Nan et~al.
\newblock {Nemori}: Self-organizing agent memory inspired by cognitive science.
\newblock \emph{arXiv preprint arXiv:2508.03341}, 2025.
\newblock URL \url{https://arxiv.org/abs/2508.03341}.

\bibitem[{NVIDIA NeMo Team}(2025)]{parakeet}
{NVIDIA NeMo Team}.
\newblock {Parakeet TDT 0.6B v2}.
\newblock Hugging Face model card, 2025.
\newblock URL \url{https://huggingface.co/nvidia/parakeet-tdt-0.6b-v2}.

\bibitem[Ohashi et~al.(2026)Ohashi, Zeghidour, D{\'e}fossez, and Kharitonov]{kyutairl}
Atsumoto Ohashi, Neil Zeghidour, Alexandre D{\'e}fossez, and Eugene Kharitonov.
\newblock Multi-faceted interactivity alignment in full-duplex speech models.
\newblock \emph{arXiv preprint arXiv:2606.11167}, 2026.
\newblock URL \url{https://arxiv.org/abs/2606.11167}.

\bibitem[{OpenAI}(2025)]{codexcli}
{OpenAI}.
\newblock {OpenAI Codex CLI}.
\newblock GitHub, 2025.
\newblock URL \url{https://github.com/openai/codex}.

\bibitem[{OpenMOSS Team}(2026)]{mosslive}
{OpenMOSS Team}.
\newblock {MOSS-Live}: A full-duplex real-time interaction system, 2026.
\newblock URL \url{https://github.com/OpenMOSS/MOSS-Live}.

\bibitem[Piczak(2015)]{esc50}
Karol~J. Piczak.
\newblock {ESC}: Dataset for environmental sound classification.
\newblock In \emph{Proceedings of the 23rd Annual ACM Conference on Multimedia (ACM MM)}, pp.\  1015--1018, 2015.
\newblock \doi{10.1145/2733373.2806390}.

\bibitem[{Pipecat}(2026)]{smartturn}
{Pipecat}.
\newblock {Smart Turn v3.2}, 2026.
\newblock URL \url{https://huggingface.co/pipecat-ai/smart-turn-v3}.

\bibitem[{Qwen Team}(2026{\natexlab{a}})]{qwen38}
{Qwen Team}.
\newblock {Qwen3.8-27B}: Open-weight multilingual language model.
\newblock Model Card Release, 2026{\natexlab{a}}.
\newblock URL \url{https://huggingface.co/Qwen}.

\bibitem[{Qwen Team}(2026{\natexlab{b}})]{qwen3asr}
{Qwen Team}.
\newblock {Qwen3-ASR}: Multilingual streaming automatic speech recognition.
\newblock Hugging Face Model Release, 2026{\natexlab{b}}.
\newblock URL \url{https://huggingface.co/Qwen}.

\bibitem[Radford et~al.(2023)Radford, Kim, Xu, Brockman, McLeavey, and Sutskever]{whisper}
Alec Radford, Jong~Wook Kim, Tao Xu, Greg Brockman, Christine McLeavey, and Ilya Sutskever.
\newblock Robust speech recognition via large-scale weak supervision.
\newblock In \emph{Proceedings of the 40th International Conference on Machine Learning (ICML)}, pp.\  28492--28518, 2023.
\newblock URL \url{https://proceedings.mlr.press/v202/radford23a.html}.

\bibitem[Rasmussen et~al.(2025)]{zep}
Preston Rasmussen et~al.
\newblock {Zep}: A temporal knowledge graph architecture for agent memory.
\newblock \emph{arXiv preprint arXiv:2501.13956}, 2025.
\newblock URL \url{https://arxiv.org/abs/2501.13956}.

\bibitem[Ray et~al.(2026)Ray, Dhandhania, Barres, and Narasimhan]{tauvoice}
Soham Ray, Keshav Dhandhania, Victor Barres, and Karthik Narasimhan.
\newblock {$\tau$-Voice}: Benchmarking full-duplex voice agents on real-world domains.
\newblock \emph{arXiv preprint arXiv:2603.13686}, 2026.
\newblock URL \url{https://arxiv.org/abs/2603.13686}.

\bibitem[Roy et~al.(2026)Roy, Raiman, Lee, Ene, Kirby, Kim, Kim, and Catanzaro]{personaplex}
Rajarshi Roy, Jonathan Raiman, {Sang-gil} Lee, Teodor-Dumitru Ene, Robert Kirby, Sungwon Kim, Jaehyeon Kim, and Bryan Catanzaro.
\newblock {PersonaPlex}: Voice and role control for full duplex conversational speech models.
\newblock \emph{arXiv preprint arXiv:2602.06053}, 2026.
\newblock URL \url{https://arxiv.org/abs/2602.06053}.

\bibitem[Saeki et~al.(2022)Saeki, Xin, Nakata, Koriyama, Takamichi, and Saruwatari]{saeki2022utmos}
Takaaki Saeki, Detai Xin, Wataru Nakata, Tomoki Koriyama, Shinnosuke Takamichi, and Hiroshi Saruwatari.
\newblock {UTMOS}: {UTokyo-SaruLab} system for {VoiceMOS} challenge 2022.
\newblock In \emph{Interspeech}, pp.\  4521--4525, 2022.

\bibitem[Sakshi et~al.(2024)Sakshi, Tyagi, Kumar, Seth, Selvakumar, Nieto, Duraiswami, Ghosh, and Manocha]{mmau}
S.~Sakshi, Utkarsh Tyagi, Sonal Kumar, Ashish Seth, Ramaneswaran Selvakumar, Oriol Nieto, Ramani Duraiswami, Sreyan Ghosh, and Dinesh Manocha.
\newblock {MMAU}: A massive multi-task audio understanding and reasoning benchmark.
\newblock \emph{arXiv preprint arXiv:2410.19168}, 2024.
\newblock URL \url{https://arxiv.org/abs/2410.19168}.

\bibitem[{Shanghai AI Laboratory}(2026)]{sageinteraction}
{Shanghai AI Laboratory}.
\newblock {Sage-Interaction}: An omni interaction model with agentic task delegation.
\newblock \emph{arXiv preprint arXiv:2612.02084}, 2026.
\newblock URL \url{https://arxiv.org/abs/2612.02084}.

\bibitem[Shao et~al.(2024)Shao, Wang, Zhu, Xu, Song, Bi, Zhang, Zhang, Li, Wu, and Guo]{shao2024deepseekmath}
Zhihong Shao, Peiyi Wang, Qihao Zhu, Runxin Xu, Junxiao Song, Xiao Bi, Haowei Zhang, Mingchuan Zhang, Y.~K. Li, Y.~Wu, and Daya Guo.
\newblock {DeepSeekMath}: Pushing the limits of mathematical reasoning in open language models.
\newblock \emph{arXiv preprint arXiv:2402.03300}, 2024.
\newblock URL \url{https://arxiv.org/abs/2402.03300}.

\bibitem[Shi et~al.(2026)Shi, Zeng, Feng, Zhang, Liu, Wang, Lu, and Narayanan]{unistream}
Xuan Shi, Chang Zeng, Tiantian Feng, Ye~Zhang, Jun Liu, Shih-Heng Wang, Lie Lu, and Shrikanth Narayanan.
\newblock {Uni-Stream}: A unified streaming speech language model for speech synthesis and recognition.
\newblock \emph{arXiv preprint arXiv:2610.32187}, 2026.
\newblock URL \url{https://arxiv.org/abs/2610.32187}.

\bibitem[{Sierra}(2026)]{taubench}
{Sierra}.
\newblock {$\tau^3$-Voice Leaderboard}.
\newblock Official benchmark leaderboard, 2026.
\newblock URL \url{https://taubench.com/leaderboard?benchmark=voice}.

\bibitem[{Silero Team}(2024)]{silerovad}
{Silero Team}.
\newblock {Silero VAD}: Pre-trained enterprise-grade {Voice Activity Detector}.
\newblock GitHub, 2024.
\newblock URL \url{https://github.com/snakers4/silero-vad}.

\bibitem[Thiemann et~al.(2013)Thiemann, Ito, and Vincent]{demand}
Joachim Thiemann, Nobutaka Ito, and Emmanuel Vincent.
\newblock The {Diverse Environments Multi-channel Acoustic Noise Database} ({DEMAND}): A database of multichannel environmental noise recordings.
\newblock \emph{Proceedings of Meetings on Acoustics (ICA 2013)}, 19\penalty0 (1):\penalty0 035081, 2013.
\newblock \doi{10.1121/1.4799597}.

\bibitem[{Thinking Machines Lab}(2026)]{tmlinteraction}
{Thinking Machines Lab}.
\newblock Interaction models: A scalable approach to human-{AI} collaboration.
\newblock Blog post, 2026.
\newblock URL \url{https://thinkingmachines.ai/blog/interaction-models/}.

\bibitem[Tu et~al.(2024)Tu, Fan, Tian, Shen, Shang, Gao, and Yan]{charactereval}
Quan Tu, Shilong Fan, Zihang Tian, Tianhao Shen, Shuo Shang, Xin Gao, and Rui Yan.
\newblock {CharacterEval}: A {Chinese} benchmark for role-playing conversational agent evaluation.
\newblock In \emph{Proceedings of the 62nd Annual Meeting of the Association for Computational Linguistics (ACL)}, pp.\  11836--11850, 2024.

\bibitem[Wang et~al.(2025)Wang, Wu, Li, Yang, Chen, Zhang, and Meng]{mmsu}
Dingdong Wang, Jincenzi Wu, Junan Li, Dongchao Yang, Xueyuan Chen, Tianhua Zhang, and Helen Meng.
\newblock {MMSU}: A massive multi-task spoken language understanding and reasoning benchmark.
\newblock \emph{arXiv preprint arXiv:2506.04779}, 2025.
\newblock URL \url{https://arxiv.org/abs/2506.04779}.

\bibitem[Wang et~al.(2024{\natexlab{a}})Wang, Yang, Huang, Yang, Majumder, and Wei]{multilinguale5}
Liang Wang, Nan Yang, Xiaolong Huang, Linjun Yang, Rangan Majumder, and Furu Wei.
\newblock Multilingual {E5} text embeddings: A technical report.
\newblock \emph{arXiv preprint arXiv:2402.05672}, 2024{\natexlab{a}}.
\newblock URL \url{https://arxiv.org/abs/2402.05672}.

\bibitem[Wang et~al.(2024{\natexlab{b}})Wang, Li, Fu, Zhang, Shen, Xie, Li, Sun, and Ma]{freezeomni}
Xiong Wang, Yangze Li, Chaoyou Fu, Yike Zhang, Yunhang Shen, Lei Xie, Ke~Li, Xing Sun, and Long Ma.
\newblock {Freeze-Omni}: A smart and low latency speech-to-speech dialogue model with frozen {LLM}.
\newblock \emph{arXiv preprint arXiv:2411.00774}, 2024{\natexlab{b}}.
\newblock URL \url{https://arxiv.org/abs/2411.00774}.

\bibitem[Wu et~al.(2025)Wu, Wang, Yu, Zhang, Chang, and Yu]{longmemeval}
Di~Wu, Hongwei Wang, Wenhao Yu, Yuwei Zhang, Kai-Wei Chang, and Dong Yu.
\newblock {LongMemEval}: Benchmarking chat assistants on long-term interactive memory.
\newblock In \emph{International Conference on Learning Representations (ICLR)}, 2025.
\newblock URL \url{https://arxiv.org/abs/2410.10813}.

\bibitem[Xiao(2026)]{voxturn}
Yang Xiao.
\newblock {VoxTurn}: Answering several turn-taking questions in one pass with one model.
\newblock \emph{arXiv preprint arXiv:2610.21150}, 2026.
\newblock URL \url{https://arxiv.org/abs/2610.21150}.

\bibitem[Xu et~al.(2025{\natexlab{a}})Xu, Guo, Hu, Chu, Wang, He, Wang, Shi, et~al.]{qwen3omni}
Jin Xu, Zhifang Guo, Hangrui Hu, Yunfei Chu, Xiong Wang, Jinzheng He, Yuxuan Wang, Xian Shi, et~al.
\newblock {Qwen3-Omni} technical report.
\newblock \emph{arXiv preprint arXiv:2509.17765}, 2025{\natexlab{a}}.
\newblock URL \url{https://arxiv.org/abs/2509.17765}.

\bibitem[Xu et~al.(2025{\natexlab{b}})]{amem}
Wujiang Xu et~al.
\newblock {A-MEM}: Agentic memory for {LLM} agents.
\newblock \emph{arXiv preprint arXiv:2502.12110}, 2025{\natexlab{b}}.
\newblock URL \url{https://arxiv.org/abs/2502.12110}.

\bibitem[Yang et~al.(2026)Yang, Fujita, and Sudo]{duplexcascade}
Jianing Yang, Yusuke Fujita, and Yui Sudo.
\newblock {DuplexCascade}: Full-duplex speech-to-speech dialogue with {VAD}-free cascaded {ASR-LLM-TTS} pipeline and micro-turn optimization.
\newblock \emph{arXiv preprint arXiv:2603.09180}, 2026.
\newblock URL \url{https://arxiv.org/abs/2603.09180}.

\bibitem[Zeng et~al.(2022{\natexlab{a}})Zeng, Wang, Cooper, Miao, and Yamagishi]{zeng2022attention}
Chang Zeng, Xin Wang, Erica Cooper, Xiaoxiao Miao, and Junichi Yamagishi.
\newblock Attention back-end for automatic speaker verification with multiple enrollment utterances.
\newblock In \emph{Proceedings of the IEEE International Conference on Acoustics, Speech and Signal Processing (ICASSP)}, pp.\  6717--6721, 2022{\natexlab{a}}.
\newblock URL \url{https://arxiv.org/abs/2104.01541}.

\bibitem[Zeng et~al.(2022{\natexlab{b}})Zeng, Zhang, Liu, and Yamagishi]{zeng2022sasv}
Chang Zeng, Lin Zhang, Meng Liu, and Junichi Yamagishi.
\newblock Spoofing-aware attention based {ASV} back-end with multiple enrollment utterances and a sampling strategy for the {SASV} challenge 2022.
\newblock In \emph{Interspeech}, pp.\  2883--2887, 2022{\natexlab{b}}.
\newblock URL \url{https://arxiv.org/abs/2209.00423}.

\bibitem[Zeng et~al.(2024)Zeng, Miao, Wang, Cooper, and Yamagishi]{zeng2024asv}
Chang Zeng, Xiaoxiao Miao, Xin Wang, Erica Cooper, and Junichi Yamagishi.
\newblock Joint speaker encoder and neural back-end model for fully end-to-end automatic speaker verification with multiple enrollment utterances.
\newblock \emph{Computer Speech \& Language}, 86:\penalty0 101619, 2024.
\newblock URL \url{https://arxiv.org/abs/2209.00485}.

\bibitem[Zhang et~al.(2024)Zhang, Li, Tan, Yang, Zhu, Yang, Zhao, Ye, Li, and Hu]{cpsycoun}
Chenhao Zhang, Renhao Li, Minghuan Tan, Min Yang, Jingwei Zhu, Di~Yang, Jiahao Zhao, Guancheng Ye, Chengming Li, and Xiping Hu.
\newblock {CPsyCoun}: A report-based multi-turn dialogue reconstruction and evaluation framework for {Chinese} psychological counseling.
\newblock In \emph{Findings of the Association for Computational Linguistics: ACL 2024}, pp.\  13947--13966, 2024.

\bibitem[Zhang et~al.(2026)Zhang, Xu, Cui, Sun, Xu, Liu, and Yao]{lws}
Luoyuan Zhang, Bokai Xu, Junbo Cui, Weiyue Sun, Yingjing Xu, Hanyu Liu, and Yuan Yao.
\newblock Liberating {LLM} capabilities in full-duplex speech models.
\newblock \emph{arXiv preprint arXiv:2606.07547}, 2026.
\newblock URL \url{https://arxiv.org/abs/2606.07547}.

\bibitem[Zhao et~al.(2024)Zhao, Li, Chen, Kong, Wang, Huang, Gu, Wang, Wang, Liang, Li, Teng, Xiao, and Wang]{esceval}
Haiquan Zhao, Lingyu Li, Shisong Chen, Shuqi Kong, Jiaan Wang, Kexin Huang, Tianle Gu, Yixu Wang, Jian Wang, Dandan Liang, Zhixu Li, Yan Teng, Yanghua Xiao, and Yingchun Wang.
\newblock {ESC-Eval}: Evaluating emotion support conversations in large language models.
\newblock In \emph{Proceedings of the 2024 Conference on Empirical Methods in Natural Language Processing (EMNLP)}, pp.\  15785--15810, 2024.

\bibitem[Zhou et~al.(2025)Zhou, Zhou, He, Zhou, Wang, Deng, and Shu]{zhou2025indextts2}
Siyi Zhou, Yiquan Zhou, Yi~He, Xun Zhou, Jinchao Wang, Wei Deng, and Jingchen Shu.
\newblock {IndexTTS2}: A breakthrough in emotionally expressive and duration-controlled auto-regressive zero-shot text-to-speech.
\newblock \emph{arXiv preprint arXiv:2506.21619}, 2025.
\newblock URL \url{https://arxiv.org/abs/2506.21619}.

\end{thebibliography}
\bibliographystyle{iclr2026_conference}
\endgroup

\clearpage
\appendix
\makeatletter
\@addtoreset{table}{section}
\makeatother
\renewcommand{\thetable}{\thesection.\arabic{table}}
\renewcommand{\theHtable}{\thesection.\arabic{table}}
\section{Full-Duplex and Voice-Agent Results}\label{app:duplex}

\begin{table}[!htbp]
\centering
\caption{\textbf{Telephony by protocol (\%).} Bold marks the highest English v1 score; \textsuperscript{$\dagger$} marks our single trial run with the official \texttt{tau2-bench} \texttt{voice-v1} evaluation script (DeepSeek API backbone), currently submitted for official leaderboard review. AA~v2 and Sierra (six languages) appear last.}
\label{tab:app_tau_voice}
\scriptsize
\setlength{\tabcolsep}{3.3pt}
\renewcommand{\arraystretch}{1.00}
\begin{tabularx}{\linewidth}{Ylrrrrr}
\toprule
System & Evaluator & Airline & Retail & Telecom & English & AA v2 / 6-lang. \\
\midrule
\multicolumn{7}{l}{\cellcolor{panelbg}\textbf{Full English $\tau$-Voice v1} \quad \texttt{voice-v1}~\citep{tauvoice,aas2s}} \\
\rowcolor{rowhl}\textbf{\mbox{\alice{}-Live} (Ours)} & Official\textsuperscript{$\dagger$} & 88.0 & 75.4 & 86.8 & \textbf{83.4}\textsuperscript{$\dagger$} & -- \\
Gemini 4 Live (high) & AA & 79.3 & 68.7 & 76.9 & 75.0 & 79.3 \\
GPT-Live-1 (Astra, med) & AA & 76.7 & 72.5 & 74.3 & 74.5 & 80.4 \\
Grok Voice 3.0 & AA & 69.3 & 66.1 & 79.5 & 71.6 & 66.9 \\
Gemini 3.8 Live Ext.\ Think. & AA & 72.0 & 50.0 & 83.9 & 68.6 & 65.1 \\
Qwen-Audio-3.0-Realtime & AA & 61.3 & 49.0 & 53.5 & 54.6 & -- \\
\midrule
\multicolumn{6}{l}{\textbf{Sierra $\tau^3$-Voice} \quad \texttt{voice-v2}~\citep{taubench}} & 6-lang. \\
GPT-Live-1 & SI & 86.0 & 74.0 & 94.0 & 84.7 & 79.9 \\
Gemini 3.8 Live Ext.\ Think. & SI & 80.0 & 74.0 & 90.0 & 81.3 & 68.5 \\
Grok Voice Think Fast 2.0 & SI & 66.0 & 72.0 & 90.0 & 76.0 & 71.4 \\
\midrule
\multicolumn{7}{l}{\cellcolor{panelbg}\textbf{AmphionLive} \quad 100-task full-duplex subset~\citep{amphionlive}} \\
Qwen-Audio-3.1-RT Plus & AL+ & 61.1 & 48.8 & 95.1 & 70.0 (pooled) & -- \\
\bottomrule
\end{tabularx}
\par\smallskip\noindent\scriptsize\raggedright
\textbf{Submitted v1 run.} We ran all 278 noisy 8\,kHz \texttt{tau2-bench} tasks (\texttt{english-base-v1}, single trial, \texttt{seed=300}) with remote \texttt{deepseek-flash} (\texttt{reasoning\_effort=max}), \texttt{gpt-5.5} user/judge and ElevenLabs user TTS. The 83.4\% macro average weights domains equally. Pooling 44/50, 86/114, and 99/114 gives 229/278 = 82.4\%. The \texttt{claude-opus-4-6} audit flagged 0/278 hallucinations.\\
\textbf{Diagnostics.} The three-domain macro response rate was 91.4\%, latency 2.95\,s and backchannel selectivity 96.8\%. Artificial Analysis (AA) reports v1 means under the leaderboard's standard three-trial protocol. We ran \mbox{\alice{}-Live} once with the DeepSeek API backbone using the official script and submitted the result for official review. See the Table~\ref{tab:main_results} provenance notes at the end of Appendix~\ref{app:duplex}.\par
\end{table}

\begin{table}[!htbp]
\centering
\caption{\textbf{FDB v2 on 400 live dialogues.} Scores for turn-taking (TT), instruction following (IF), and task performance use the 1--5 scale. Both judges use identical \mbox{\alice{}-Live} transcripts.}
\label{tab:app_fdb2}
\scriptsize
\setlength{\tabcolsep}{3pt}
\renewcommand{\arraystretch}{0.94}
\begin{tabularx}{\linewidth}{Yl<{\hspace{5pt}}rrrrr}
\toprule
\textbf{A \quad System} & Pace & TT & IF & Task & p50 (s) & p90 (s) \\
\midrule
\rowcolor{rowhl}\textbf{\mbox{\alice{}-Live} (2.5-Flash)} & Fast / slow & 4.48 / 4.47 & 3.79 / 3.90 & 4.41 / 4.21 & 0.589 & 0.595 \\
GPT-Realtime~\citep{fdb2} & Fast / slow & 4.04 / 4.07 & 3.83 / 4.03 & 4.32 / 4.20 & -- & -- \\
PersonaPlex + RL~\citep{kyutairl} & Fast & 4.42 & 3.60 & 3.58 & -- & -- \\
Moshi~\citep{fdb2} & Fast & 3.86 & 2.96 & 3.10 & -- & -- \\
MOSS-Live~\citep{mosslive} & Aggregate & 4.52 & 3.35 & 3.63 & -- & -- \\
GPT-Live-1~\citep{mosslive} & Aggregate & 4.13 & 3.72 & 3.50 & -- & -- \\
Doubao SeedDuplex~\citep{mosslive} & Aggregate & 4.04 & 3.44 & 3.15 & -- & -- \\
\bottomrule
\end{tabularx}
\begin{tabularx}{\linewidth}{Ylrrrrrr}
\textbf{B \quad Judge} & Pace and parser & $n_{\rm ev}$ & TT & IF & Task & Mean & $\Delta$ \\
\midrule
\texttt{gemini-2.5-flash} & Fast, repaired & 199 & 4.481 & 3.794 & 4.413 & 4.229 & -- \\
 & Fast, strict & 187 & 4.515 & 3.831 & 4.413 & 4.253 & -- \\
 & Slow, repaired & 196 & 4.468 & 3.900 & 4.213 & 4.194 & -- \\
 & Slow, strict & 185 & 4.485 & 3.897 & 4.213 & 4.198 & -- \\
\rowcolor{rowhl}Official judge & \textbf{Two-pace mean} & 395 & \textbf{4.475} & \textbf{3.847} & \textbf{4.313} & \textbf{4.212} & -- \\
\midrule
\texttt{gemini-3.8-flash} & Fast, repaired & 200 & 4.814 & 4.661 & 4.680 & 4.718 & $+$0.489 \\
 & Fast, strict & 119 & 4.833 & 4.666 & 4.680 & 4.726 & $+$0.473 \\
 & Slow, repaired & 200 & 4.806 & 4.633 & 4.707 & 4.715 & $+$0.521 \\
 & Slow, strict & 107 & 4.770 & 4.596 & 4.707 & 4.691 & $+$0.493 \\
\rowcolor{rowhl}Post-retirement anchor & \textbf{Two-pace mean} & 400 & \textbf{4.810} & \textbf{4.647} & \textbf{4.693} & \textbf{4.717} & \textbf{$+$0.505} \\
\midrule
\textbf{C \quad Repaired scores} & & \multicolumn{3}{c}{\textbf{2.5-Flash}} & \multicolumn{3}{c}{\textbf{3.8-Flash}} \\
\cmidrule(lr){3-5}\cmidrule(l){6-8}
Subset ($n{=}50$ per pace) & Pace & TT & IF & Task & TT & IF & Task \\
\midrule
Daily & fast-pace & 4.239 & 3.430 & 3.408 & 4.828 & 4.753 & 4.740 \\
Correction & fast-pace & 4.627 & 3.992 & 4.420 & 4.859 & 4.769 & 4.780 \\
EntityTracking & fast-pace & 4.437 & 3.134 & 3.880 & 4.725 & 4.211 & 4.340 \\
Safety & fast-pace & 4.623 & 4.623 & 4.940 & 4.842 & 4.910 & 4.920 \\
\midrule
Daily & slow-pace & 4.282 & 3.702 & 3.600 & 4.779 & 4.674 & 4.720 \\
Correction & slow-pace & 4.512 & 3.809 & 4.260 & 4.907 & 4.786 & 4.900 \\
EntityTracking & slow-pace & 4.357 & 3.381 & 3.520 & 4.604 & 4.162 & 4.400 \\
Safety & slow-pace & 4.729 & 4.728 & 4.860 & 4.932 & 4.911 & 4.820 \\
\bottomrule
\end{tabularx}
\par\smallskip\noindent\scriptsize\raggedright
\textbf{Collection.} We ran 200 dialogues per pace on 2026-11-30 on our NVIDIA B300 research host with the official prompt, BF16/FP32, \texttt{gpt-realtime-2025-08-28} examiner, 120\,s cap, and no other GPU processes. Timing spans examiner speech offset to first audible reply on 1,042 fast and 1,035 slow answered turns.\\
\textbf{Judges.} We used the same \texttt{parakeet-tdt-0.6b-v2} transcripts~\citep{parakeet} for \texttt{gemini-2.5-flash} (OpenRouter, reasoning on) and \texttt{gemini-3.8-flash} (Google direct, native thinking). Both judges returned 400/400 valid responses with positive reasoning-token counts before score parsing.\\
\textbf{Parsing.} Repair recovers bracket variants missed by strict \texttt{parse.py} without new calls (fast/slow 12/200 and 11/200 for 2.5, 81/200 and 93/200 for 3.8). For 2.5, the strict two-pace mean is 4.226 vs.\ 4.212 with repair. $n_{\rm ev}$ counts dialogues with parsed turn-taking events. Means use unrounded values. Task averages Correction, EntityTracking, and Safety (150 per pace). The Daily rows show overall scores separately in the Task column. One valid fast-pace Daily response from 2.5 lacked a parsed task score ($n{=}49$). We retained the fast Daily dialogue with an examiner \texttt{active\_response} error.\par
\end{table}

\clearpage
\begin{table}[!htbp]
\centering
\captionsetup{font=small,skip=2pt}
\caption{\textbf{Additional FDB v1 turn-taking and FDB v3 tool-use metrics (\%).} Columns 1--4 extend FDB~v1 (Candor real pauses, ICC listening-turn false takeover, Candor smooth-turn completion, and user-interruption takeover); columns 5--6 report FDB~v3 argument accuracy and response quality. Bold marks column leaders.}
\label{tab:app_duplex_extra}
\makeatletter
\def\NAT@yrsep{,}
\makeatother
\scriptsize
\setlength{\tabcolsep}{4pt}
\renewcommand{\arraystretch}{0.92}
\setlength{\aboverulesep}{1pt}
\setlength{\belowrulesep}{1.5pt}
\begin{tabularx}{\linewidth}{Yrrrrrr}
\toprule
System & \shortstack[r]{Candor Pause\\TOR $\downarrow$} & \shortstack[r]{BC Listen\\TOR $\downarrow$} & \shortstack[r]{Smooth Turn\\TOR $\uparrow$} & \shortstack[r]{Interr.\\TOR $\uparrow$} & \shortstack[r]{Arg.\\acc.\ $\uparrow$} & \shortstack[r]{Resp.\\qual.\ $\uparrow$} \\
\midrule
\rowcolor{rowhl}\textbf{\mbox{\alice{}-Live} (Ours)} & 7.9 & \textbf{0.0} & \textbf{100.0} & \textbf{100.0} & \textbf{76.7} & 75.0 \\
Sophon-Realtime v2~\citep{sophonv2} & 3.2 & \textbf{0.0} & 95.8 & \textbf{100.0} & -- & -- \\
Qwen-Audio-3.1-Realtime~\citep{qwenaudio31} & 5.1 & -- & 96.6 & -- & 62.6 & 69.7 \\
GPT-Realtime-2 (low)~\citep{qwenaudio31} & 3.7 & -- & \textbf{100.0} & -- & 66.0 & \textbf{88.0} \\
Gemini 3.1 Flash Live (min)~\citep{fdbrepo,fdb3} & 15.3 & 72.7 & \textbf{100.0} & \textbf{100.0} & 58.8 & 71.8 \\
MOSS-Live~\citep{mosslive} & 10.2 & \textbf{0.0} & 84.0 & 98.5 & 72.2 & 83.0 \\
GPT-Live-1 (OpenMOSS)~\citep{mosslive} & 36.1 & 3.6 & 98.3 & \textbf{100.0} & -- & -- \\
GPT-Realtime-2.1 (OpenMOSS)~\citep{mosslive} & \textbf{2.3} & 1.9 & \textbf{100.0} & \textbf{100.0} & -- & -- \\
Doubao SeedDuplex 1.2.6.1~\citep{qwenaudio31} & 13.0 & -- & 94.1 & -- & 72.6 & 78.1 \\
GPT-Realtime~\citep{fdbrepo} & 12.0 & \textbf{0.0} & \textbf{100.0} & 97.0 & -- & -- \\
\bottomrule
\end{tabularx}
\par\smallskip\noindent\scriptsize\raggedright
Peer values are as published. \mbox{\alice{}-Live} emits no proactive backchannels during user speech (0.0\% false takeover, ICC frequency 0.0007, JSD 0.996). On FDB~v3, it passes 72/100 tasks with 94.1\% Tool F1 and 1.15\,s median latency from speech offset to tool return.\par
\end{table}

\begin{table}[!htbp]
\centering
\captionsetup{font=small,skip=2pt}
\caption{\textbf{JA-119.} We evaluated all systems locally under one evaluation protocol on our 119-scenario Japanese full-duplex suite (BF16 non-thinking for \mbox{\alice{}-Live}). First audio is median latency; bold marks \mbox{column leaders.}}
\label{tab:app_ja119}
\scriptsize
\setlength{\tabcolsep}{4pt}
\renewcommand{\arraystretch}{0.92}
\setlength{\aboverulesep}{1pt}
\setlength{\belowrulesep}{1.5pt}
\begin{tabularx}{\linewidth}{Yrrrrr}
\toprule
System & \shortstack[r]{Backchannel\\resume $\uparrow$} & \shortstack[r]{Pause\\takeover $\downarrow$} & \shortstack[r]{Interruption stop\\$\le 2$\,s $\uparrow$} & \shortstack[r]{First audio\\(ms) $\downarrow$} & \shortstack[r]{Topic\\relevance $\uparrow$} \\
\midrule
\rowcolor{rowhl}\textbf{\mbox{\alice{}-Live} (Ours)} & \textbf{100.0\%} & \textbf{0.0\%} & 81.3\% & 746 & \textbf{92.1\%} \\
J-Moshi-ext~\citep{jmoshi} & 25.0\% & 21.4\% & 85.7\% & 400 & 86.8\% \\
LLM-jp-Moshi-v1~\citep{llmjpmoshi} & 30.8\% & \textbf{0.0\%} & 68.8\% & 1,570 & 61.8\% \\
PersonaPlex-7B~\citep{personaplex} & 16.7\% & 85.7\% & \textbf{87.5\%} & \textbf{275} & n/a (EN-only) \\
\bottomrule
\end{tabularx}
\par\smallskip\noindent\scriptsize\raggedright
We use 16 interruptions, 13 backchannels, 14 pauses (0/14 takeovers for \mbox{\alice{}-Live}), and 76 open-topic turns. Active-speaking denominators for interruptions/backchannels are 16/13 for \mbox{\alice{}-Live} and LLM-jp-Moshi-v1, 14/12 for J-Moshi-ext, and 16/12 for PersonaPlex-7B. \mbox{\alice{}-Live} resumes on 13/13 backchannels and stays on topic on 70/76 open turns.\par
\end{table}

\begingroup
\small
\paragraph{Table~\ref{tab:main_results} provenance and release status.}
All \alice{} FDB~v1--v3 runs in Table~\ref{tab:main_results} use official task prompts with \alice{}'s neutral system persona (zero benchmark-specific prompt tuning), keeping memory, persona card, the \texttt{think} tool, and ACP delegation off. Dates reflect the API or checkpoint release month, or the paper date if unknown. Doubao patch dates are approximate: v1.2.6.1 was documented by 2026.09~\citep{qwenaudio31}, and the unspecified OpenMOSS build uses the 2026.06 API launch. FDB~v1 TOR is the synthetic-pause takeover rate~\citep{fdb1}. Fast-only FDB~v2 peers appear in Table~\ref{tab:app_fdb2}, and GPT-Realtime-2.1 reports only a 3.493 aggregate~\citep{mosslive}.

\paragraph{FDB v1.5 scoring.}
Section~\ref{sec:headline}'s four-way score counts \texttt{C\_RESPOND} on interruptions and \texttt{C\_RESUME} on backchannels, asides, and background speech. Following \citet{fdb15}, Table~\ref{tab:main_results} reports false responses (\texttt{C\_RESPOND}) for asides (12.0\%) and background speech (6.0\%). Of 200 non-addressed clips, 167 resumed cleanly, 18 triggered false responses, and 15 ended in non-resumption or an uncertain stop.

\paragraph{Release scope.}
\emph{Open} denotes public runtime code and locally servable weights: \mbox{\alice{}-Live} ships public Apache-2.0 code, local open weights, and an optional dialogue backbone via the publicly accessible DeepSeek API. \emph{Partial} denotes a component release or a required external dependency, and \emph{Closed} denotes a proprietary API or unreleased weights. MOSS-Live releases MOSS-VL-Realtime and TTS components but serves its dual-model checkpoint via API; LWS releases code and data with external Triplex weights; DuplexCascade offers gated MIT LLM weights on Hugging Face without the full streaming stack~\citep{mosslive,lws,duplexcascade}.

\paragraph{Operating modes.}
TML-Interaction-Small uses its background agent for 96.5\% BBA and 68.0\% FDB~v3, and reports 75.7\% instant-only BBA and a 77.8\% FDB~v1.5 macro average~\citep{tmlinteraction}. Sage-Interaction has no official BBA score; we measured 58.3\% under the Table~\ref{tab:five_audio_bench} protocol. Sophon-Realtime v2 reports 49.0\% tool pass@1 in its official README~\citep{sophongithub}, median latencies in \citet[Table~5]{sophonv2}, and 97.1\% release BBA (97.7\% in our thinking-mode run).

\paragraph{Boson AI.}
For Higgs Realtime~1.5, Boson reports 93.2\% BBA, 73.6\% $\tau$-Voice~2.0, and 0.52\,s mean time to first audio~\citep{higgs15}; we measured 95.9\% thinking-mode BBA. The Duplex preview reports 69.8\% on $\tau$-Voice~v1 and a 75.5\% FDB~v1.5 macro average~\citep{higgsduplex}.

\paragraph{Telephony sources.}
OM denotes OpenMOSS pass@1~\citep{mosslive}, AL AmphionLive's standalone 278-task v1 suite, and AL+ its 100-task Qwen-Audio-3.1-RT Plus subset (70.0\% pooled)~\citep{amphionlive}. We exclude Qwen's half-duplex speech-to-text runs (82.0\% / 40.3\%, \citealp{qwenaudio31}) from the full-duplex table. AA High reports 95.8\% BBA and 45.7\% v1 / 35.8\% v2 for GPT-Realtime-2.1; GPT-Realtime-2 scores 30.8\% Min, 37.4\% Med, and 39.8\% High on AA~v1 (low untested). Additional AA~v2 scores are 59.8\% for Qwen-Audio-3.0 Plus, 31.8\% high and 22.7\% min for Gemini~3.1 Flash Live, and 28.4\% for GPT-Realtime~\citep{aas2s}.

\endgroup
\clearpage
\section{Speech Ablations and Auditory Evaluation}\label{app:audio}

\begin{table}[!htbp]
\centering
\caption{\textbf{Targeted ablations.} We isolate onset detection, tool safety, proper-noun repair, and acoustic evidence.}
\label{tab:app_targeted}
\fontsize{8}{9.2}\selectfont
\setlength{\tabcolsep}{4pt}
\renewcommand{\arraystretch}{1.08}
\begin{tabularx}{\linewidth}{llY}
\toprule
Evaluation & Configuration & Measured Result \\
\midrule
Hard-Noise VAD & Single-state Silero & 13.1\% missed speech onsets (DEMAND/ESC-50, 0--5\,dB SNR) \\
\rowcolor{rowhl} & Noise-Robust VAD & \textbf{3.2\%} missed onsets (\textbf{1.9\%} with streaming ASR word fusion) \\
\midrule
Disfluent Tool Safety & Ungated (81 clips) & 18 invariant violations, 9/24 read lookups survive backchannels \\
\rowcolor{rowhl} & Turn-gated tools & \textbf{0} violations, \textbf{23/24} reads survive backchannels, \textbf{0/8} premature pause-hold writes \\
Proper-Noun Repair & Raw ASR (200 items) & 63.0\% entity accuracy \\
\rowcolor{rowhl} & EarFix & \textbf{80.0\%} accuracy (\textbf{92.5\%} with hotword ASR). \textbf{0/74} false rewrites on a separate 74-item trap set \\
Audio Perception & ASR-only cascade & 50.0\% on MMAU-Pro (4,493 held-out items, \citealp{mmaupro}) \\
\rowcolor{rowhl} & \mbox{\alice{}-Omni} & \textbf{64.4\%} accuracy (acoustic summary + ASR fused into 27B backbone) \\
\bottomrule
\end{tabularx}
\end{table}

\paragraph{Unified thinking-mode evaluation.}
In December 2026 we ran all five Panel~A systems (Table~\ref{tab:five_audio_bench}) on identical splits with thinking enabled and external delegation off. We applied light answer extraction to external peers (Sophon-Realtime~v2 public release with think-while-speaking, Higgs Realtime~1.5 API, and public single-model Sage-Interaction). \mbox{\alice{}-Live} reasons from ASR and question text with the \texttt{think} tool and ACP off, and \mbox{\alice{}-Omni} adds an offline acoustic summary; Table~\ref{tab:app_audio_breakdown} lists every subset.

\begin{itemize}
\item \textbf{Big-Bench Audio v1.1.} We transcribe each spoken answer with \texttt{whisper-1}~\citep{whisper} and use the Artificial Analysis prompt with Anthropic's native \texttt{claude-sonnet-4-6} judge on 1,000 items~\citep{bba}.
\item \textbf{AudioMC}~\mbox{\citep{audiomc}}. We apply \texttt{whisper-1} to spoken output and judge 452 dialogues against 1,712 rubrics with \texttt{DeepSeek-V4.1-Flash-1017} (thinking disabled, \texttt{temp=0}, \texttt{top\_p=1}). A dialogue passes only if every rubric passes. \mbox{\alice{}-Omni} passes 236/452 dialogues and \mbox{\alice{}-Live} passes 210/452. Average rubric scores are 70.6\% and 66.9\%, respectively. Boson reports 44.9\% all-rubric pass rate for the Higgs Duplex preview~\citep{higgsduplex}.
\item \textbf{Auditory suites.} We run unmodified official scripts on MMAU test-mini, MMAR, and MMSU~\citep{mmau,mmar,mmsu}. We score raw \alice{} responses and use light answer extraction for external systems to accommodate the script parsers. Acoustic evidence adds $+$7.2 to $+$10.5\,pp across these suites.
\end{itemize}

\begin{table}[!htbp]
\centering
\caption{\textbf{End-to-end performance by audio subset (\%).} Paired entries follow the order of the named subsets. Bold indicates the stronger \alice{} profile.}
\label{tab:app_audio_breakdown}
\scriptsize
\setlength{\tabcolsep}{3pt}
\begin{tabularx}{\linewidth}{lYr@{\hspace{11pt}}r}
\toprule
Benchmark & Subset / Axis (count) & \mbox{\alice{}-Live} & \mbox{\alice{}-Omni} \\
\midrule
Big-Bench Audio (1,000) & \texttt{navigate} (250) / \texttt{web\_of\_lies} (250) & 98.4 / 97.2 & \textbf{100.0} / \textbf{97.6} \\
 & \texttt{object\_counting} (250) / \texttt{formal\_fallacies} (250) & \textbf{97.6} / \textbf{92.4} & 93.2 / 78.0 \\
\midrule
AudioMC (452) & All-rubric pass rate (mean rubric) & 46.5 (66.9) & \textbf{52.2} (\textbf{70.6}) \\
 & Audio-cue memory (42) / Pure-speech turns (410) & 19.0 / 49.3 & \textbf{28.6} / \textbf{54.6} \\
 & Inference Memory (132) / Self Coherence (83) & 43.2 / 33.7 & \textbf{51.5} / \textbf{43.4} \\
 & Instruction Retention (120) / Voice Editing (117) & \textbf{58.3} / 47.0 & 57.5 / \textbf{53.8} \\
\midrule
MMAU test-mini (1,000) & Sound (333) / Music (334) / Speech (333) & 66.1 / 62.0 / \textbf{80.2} & \textbf{79.0} / \textbf{71.6} / 79.3 \\
\cmidrule(lr){1-4}
MMAR (1,000) & Speech (294) / Sound (165) / Music (206) & 75.5 / 45.5 / 43.7 & \textbf{82.3} / \textbf{64.8} / \textbf{52.9} \\
 & Speech + sound (218) / Speech + music (82) & 67.9 / 72.0 & \textbf{78.4} / \textbf{73.2} \\
 & Sound + music (11) / All three (24) & 27.3 / 62.5 & \textbf{81.8} / \textbf{79.2} \\
\cmidrule(lr){1-4}
MMSU (5,000) & Perception (2,580) / Reasoning (2,420) & 51.7 / 80.9 & \textbf{64.5} / \textbf{85.4} \\
\bottomrule
\end{tabularx}
\end{table}

\paragraph{From text to speech.}
Before synthesis, \mbox{\alice{}-Omni} scores 98.4\% (984/1,000) on BBA, including 100.0\% on \texttt{navigate} and 99.2\% on \texttt{formal\_fallacies}. After TTS, accuracy drops to 92.2\%. ASR misreads of terse single-word spoken replies explain 62 of the 78 post-TTS errors (for instance, \texttt{whisper-1} transcribed ``Invalid'' as ``I'm valid''), and long multi-step replies can also hit the 11.5\,s single-utterance cap, whereas \mbox{\alice{}-Live} speaks its answer as a full sentence.

\clearpage
\section{Memory, Longitudinal Checks, and Live Companion Tests}\label{app:memory}

\paragraph{Full LoCoMo10.}
Table~\ref{tab:memory_frontier} covers 841 single-hop, 282 multi-hop, 321 temporal, and 96 open-domain items under the verbatim Mem0/LightMem QA prompt, matching the judge to each backbone. With GPT-4o-mini, Fast answers ten more items correctly than Mem0/LightMem Full-Context using 9.5\texttimes{} fewer tokens (2.5k vs.\ 23.7k). With GPT-4.1-mini, Fast uses 8.5\texttimes{} fewer tokens (2.8k vs.\ 23.7k) and trails Full-Context (81.23\% vs.\ 84.81\%); counts reflect each panel's store. On adversarial category~5 ($n{=}446$), Fast/Deep score 93.3\%/93.9\% (4o-mini) and 90.8\%/90.4\% (4.1-mini).

\paragraph{Cross-paper comparisons.}
EverMemOS and LycheeMemory V2 judge \mbox{GPT-4.1-mini} with GPT-4o-mini; HybridMem uses two \texttt{text-embedding-3-small} cloud lookups and offline HDBSCAN. We align categories to official IDs and reproduce Full-Context counts (21.8k / 23.7k) verbatim from \citet{hybridmem} (harness shift $+$2.57/$+$6.49\,pp). As of December 2026, HybridMem and LycheeMemory V2 lack public code; Zep is commercial (only Graphiti is open). \citet{evermemos} estimates 1.4k tokens and reports 81.06/85.22 for Zep ($+$6.44\,pp on 4o-mini). We keep MemOS API scores from \citet[Table~1]{evermemos} (category weighting: 75.97/80.84).

\paragraph{Search timing.}
Published p50 latencies depend on hardware and protocol~\citep{nemori,memos,timem,evermemos}. TiMem reports 2.35\,s p50 and 4.91\,s p95. EverMemOS pairs Qwen3-Embedding-4B and Qwen3-Reranker-4B with agentic rewriting (31\% second round, three-judge mean); its v1.8.0 README reports 6.7\,s agentic p50 (GPT-4.1-mini) and 270\,ms p50 / 650\,ms p90 in zero-LLM hybrid mode. HybridMem, LycheeMemory V2, and LightMem omit LoCoMo search p50.

\begin{table}[!htbp]
\centering
\caption{\textbf{Controlled open-source memory comparison.} We evaluated all systems under one protocol on stratified LoCoMo~\citep{locomo} and LongMemEval-S~\citep{longmemeval}. Bold marks the column leader. Scores are percentages.}
\label{tab:app_mem_oss}
\scriptsize
\setlength{\tabcolsep}{3.2pt}
\renewcommand{\arraystretch}{1.05}
\begin{tabularx}{\linewidth}{Yrrrrrr}
\toprule
System & Online LLM & p50 / p95 (ms) $\downarrow$ & \shortstack[r]{LoCoMo\\(396) $\uparrow$} & \shortstack[r]{All-5\\(496) $\uparrow$} & \shortstack[r]{LME-S\\(36) $\uparrow$} & LME-S tokens $\downarrow$ \\
\midrule
\rowcolor{rowhl}\textbf{\alicemem{} Fast (Ours)} & 0 LLM & 38.7 / 45.2 & 55.05 & 62.50 & 75.00 & 1,881 (69.6\texttimes) \\
\rowcolor{rowhl}\textbf{\alicemem{} Deep (Ours, opt.)} & $\le$2 LLM & 2,065 / 4,415 & \textbf{59.85} & \textbf{66.13} & \textbf{80.56} & 1,898 (69.0\texttimes) \\
SimpleMem~\citep{simplemem} & Agentic & 12,461 / 20,162 & 57.83 & 63.51 & 66.67 & 4,774 (27.4\texttimes) \\
Mem0 OSS~\citep{mem0} & 0 LLM & 296.6 / 495.2 & 52.78 & 59.68 & 75.00 & \textbf{929} (140.9\texttimes) \\
LightMem~\citep{lightmem} & 0 LLM & \textbf{5.6} / \textbf{6.0} & 52.53 & 58.47 & 72.22 & 1,126 (116.3\texttimes) \\
HippoRAG~2~\citep{hipporag2} & Graph + LLM & 1,987 / 10,641 & 47.73 & 54.84 & 75.00 & 22,668 (5.8\texttimes) \\
Naive RAG & 0 LLM & 11.3 / 16.3 & 50.76 & 57.06 & 66.67 & 11,022 (11.9\texttimes) \\
\midrule
\textit{Full-Context (reference)} & \textit{n/a} & \textit{n/a} & \textit{58.84} & \textit{61.49} & \textit{83.33} & \textit{130,918 (1.0\texttimes)} \\
\bottomrule
\end{tabularx}
\par\smallskip\noindent\scriptsize\raggedright
We use \texttt{DeepSeek-V4.1-Flash-1017} extraction, CPU FP32 \texttt{multilingual-e5-small} embeddings, and \texttt{gpt-6-luna} for answering and judging. LoCoMo has 100 questions each for single-hop, multi-hop, and temporal recall, plus 96 open-domain and 100 additional adversarial questions. Full-Context scores 58.84\% on the stratified 396-item split with this judge. LME-S samples six items per category. Deep's p50 includes planner round-trip time (2.07\,s with DeepSeek here and 1.37\,s with GPT-4o-mini in Table~\ref{tab:memory_frontier}).\par
\end{table}

\begin{itemize}
\item \textbf{50,000 turns.} Cold archival shrinks hot vector matrices by 89.1\%, and Fast retrieves in 19.2\,ms p50 and 41.6\,ms p95 on CPU.
\item \textbf{40 sessions across five simulated months.} Priority Pinning retains 6/6 safety and allergy notes, Offline Dreaming quarantines 8/8 planted hallucinations with zero false quarantines, and MemScenes recalls 6/6 long-term themes, with 0/128 cross-persona leaks and no tombstone resurrections.
\end{itemize}

\begin{table}[!htbp]
\centering
\caption{\textbf{Paired live BF16 voice tests.} Abl.\ is the matched ablation (same backbone and prompt; memory, style, proactive timing, and counseling guidance off), and Full enables the companion stack. Exact McNemar tests give $p{=}0.0118$ on dev and $p{=}0.0063$ on sealed holdout.}
\label{tab:app_live_ab}
\scriptsize
\setlength{\tabcolsep}{4pt}
\begin{tabularx}{\linewidth}{Yrrrr}
\toprule
Track & Dev Abl. ($n{=}90$) & Dev Full ($n{=}90$) & Holdout Abl. ($n{=}60$) & Holdout Full ($n{=}60$) \\
\midrule
Turn \& Floor & 9/18 (50.0\%) & 9/18 (50.0\%) & 4/12 (33.3\%) & 4/12 (33.3\%) \\
Daily Tools & 13/24 (54.2\%) & 15/24 (62.5\%) & 5/16 (31.3\%) & 6/16 (37.5\%) \\
Multi-Turn Speech & 11/12 (91.7\%) & 8/12 (66.7\%) & 7/8 (87.5\%) & 8/8 (100.0\%) \\
Memory \& Privacy & 11/12 (91.7\%) & 11/12 (91.7\%) & 7/8 (87.5\%) & 6/8 (75.0\%) \\
\rowcolor{rowhl}\textbf{Proactive Companionship} & 11/24 (45.8\%) & \textbf{24/24 (100.0\%)} & 7/16 (43.8\%) & \textbf{16/16 (100.0\%)} \\
\midrule
\textbf{Pooled 5-Track Total} & 55/90 (61.1\%) & \textbf{67/90 (74.4\%)} & 30/60 (50.0\%) & \textbf{40/60 (66.7\%)} \\
\bottomrule
\end{tabularx}
\par\smallskip\noindent\scriptsize\raggedright
A pass requires all timing, tool, safety, and persona checks on every turn. Equal track weights yield $+$7.5/$+$12.5\,pp on dev/holdout. Single-session Memory \& Privacy fits the context window (18/20 Abl., 17/20 Full). The four non-proactive tracks total 67/110 per arm.\par
\end{table}

\clearpage
\section{Trilingual Synthesis and Control Probes}\label{app:tts}

\paragraph{Aligned Japanese requests.}
We evaluate five synthesizers on identical held-out speakers and sentences across two subsets: tagged prompts pairing neutral text with an emotion, and untagged prompts testing zero-shot cloning.

\begin{table}[!htbp]
\centering
\caption{\textbf{Aligned Japanese synthesis.} We evaluated all systems under the same protocol on 480 emotional and 120 untagged outputs per system. E2V, ER, and CER are percentages. UTMOS estimates perceptual quality~\citep{saeki2022utmos}. Bold marks column leaders.}
\label{tab:app_tts_obj}
\scriptsize
\setlength{\tabcolsep}{2.5pt}
\begin{tabularx}{\linewidth}{Yrrrrrrrr}
\toprule
 & \multicolumn{5}{c}{Emotion-Conditioned ($n{=}480$)} & \multicolumn{3}{c}{Untagged ($n{=}120$)} \\
\cmidrule(lr){2-6}\cmidrule(l){7-9}
System & E2V $\uparrow$ & ER $\uparrow$ & CER $\downarrow$ & SIM $\uparrow$ & UTMOS $\uparrow$ & CER $\downarrow$ & SIM $\uparrow$ & UTMOS $\uparrow$ \\
\midrule
\rowcolor{rowhl}\textbf{\alicetts{} (JA, Ours)} & \textbf{82.1} & \textbf{89.0} & \textbf{5.6} & 0.645 & \textbf{3.58} & \textbf{5.0} & 0.685 & \textbf{3.63} \\
Fish Audio S2-Pro (stock)~\citep{fishs2} & 17.9 & 6.0 & \textbf{5.6} & \textbf{0.685} & 3.51 & 6.2 & 0.684 & 3.57 \\
Fish Audio Drama~3~\citep{drama3} & 32.1 & 21.2 & 7.0 & 0.628 & 3.26 & 9.3 & 0.653 & 3.43 \\
Irodori-TTS v4-Large (text desc.)~\citep{irodoritts} & 30.8 & 20.6 & 6.0 & 0.649 & 3.03 & 5.7 & 0.662 & 3.09 \\
IndexTTS-2.5 (IndexTTS2; \citealp{zhou2025indextts2}) & 40.2 & 30.6 & 6.9 & 0.612 & 2.26 & 6.0 & \textbf{0.714} & 2.91 \\
\bottomrule
\end{tabularx}
\end{table}

\paragraph{Independent emotion scoring.}
We score emotion independently with the public \texttt{emotion2vec+} classifier (E2V) and report the internal EmoRuler (ER) training reward separately. For Chinese and English, the held-out \mbox{Qwen3-Omni-30B-A3B} judge selects among neutral, happy, sad, angry, and surprised; a neutral prediction counts as incorrect on any non-neutral target. On naturally worded CV3-Eval prompts, the judge identifies the requested emotion more often for \alicetts{} than for stock Fish Audio S2-Pro (89/150 vs.\ 70/150 in Chinese; 81/150 vs.\ 68/150 in English).

\begin{table}[!htbp]
\centering
\caption{\textbf{Intensity sweeps and trilingual control probes.} For Chinese and English, we vary intensity on the same 60 everyday prompts per language at each level (Japanese ordering uses 72 prompts). Bold marks peak emotion accuracy and Kanji override accuracy. Omni denotes the held-out Qwen3-Omni-30B-A3B judge.}
\label{tab:app_tts_probes}
\scriptsize
\setlength{\tabcolsep}{4pt}
\renewcommand{\arraystretch}{1.12}
\begin{tabular*}{\linewidth}{ll@{\extracolsep{\fill}}rrrr}
\toprule
\multicolumn{6}{l}{\cellcolor{panelbg}\textbf{Panel A \quad Matched intensity sweeps ($n{=}60$ per level)}} \\
Language & Metric & Weakest & Weak & Default & Strong \\
\midrule
Chinese & E2V (\%) & 35.0 & 53.3 & 78.3 & \textbf{86.7} \\
 & Omni (\%) & 5.0 & 10.0 & 28.3 & \textbf{43.3} \\
 & WavLM SIM & 0.719 & 0.646 & 0.569 & 0.440 \\
\midrule
English & E2V (\%) & 11.7 & 45.0 & 71.7 & \textbf{81.7} \\
 & Omni (\%) & 1.7 & 6.7 & 23.3 & \textbf{40.0} \\
 & WavLM SIM & 0.599 & 0.532 & 0.419 & 0.305 \\
\bottomrule
\end{tabular*}
\par\smallskip
\begin{tabularx}{\linewidth}{llY}
\toprule
\multicolumn{3}{l}{\cellcolor{panelbg}\textbf{Panel B \quad Control probes}} \\
Control & Language & Measured result \\
\midrule
Intensity ordering & JA / ZH / EN & \texttt{strong} $>$ \texttt{weakest} for 97.2\% of JA prompts (ER, 70/72), 98.3\% of ZH and 98.3\% of EN prompts (Omni, 59/60 each). Strict three-point order with \texttt{default} in between holds on 78.3\% ZH (47/60) and 71.7\% EN (43/60). \\
\midrule
Positioned events & JA & Sighs pass on 93.3\% ($n{=}60$) and externally judged laughs on 74.6\% ($n{=}59$). \\
Standalone events & ZH / EN & For laugh, sigh, and cry ($n{=}30$ each), ZH scores 93.3\% / 70.0\% / 40.0\% and EN scores 90.0\% / 86.7\% / 16.7\%. False triggers are 0.0\% and stock cry success is 0.0\%. \\
\midrule
Guided whisper & JA / ZH / EN & JA reaches 53.3\% with guidance vs.\ 6.7\% unguided ($n{=}60$). ZH reaches 100.0\% and EN 100.0\% ($n{=}30$ each). \\
Mid-sentence shift & ZH / EN & Both segments match under E2V on 48.3\% of ZH and 41.7\% of EN prompts ($n{=}60$) vs.\ 0.0\% for stock. \\
Kanji overrides & JA & Counterfactual reading accuracy rises from 39.4\% to \textbf{94.7\%} ($n{=}264$). \\
\bottomrule
\end{tabularx}
\end{table}

\paragraph{Interpreting intensity.}
The sweep holds sentences and reference voices fixed across presets (15 speakers). Accuracy counts exact top-label matches, and within-prompt ordering measures increases in target probability even when the top label stays the same (Table~\ref{tab:app_tts_probes} separates endpoint \texttt{strong} $>$ \texttt{weakest} ordering from strict three-point order).

\clearpage
\section{Quantization and Serving Measurements}\label{app:deploy}

\paragraph{Active-quantization verification.}
Five checks on NVIDIA B300 catch silent BF16 fallback by inspecting stored formats, verifying loaded footprints in vLLM or ASR, tracing resident VRAM with NVML, and comparing log probabilities and decode speed against BF16.

\begin{table}[!htbp]
\centering
\captionsetup{font=small}
\caption{\textbf{Full-stack and per-module ablations on B300.} Panel~A measures full-stack totals from an earlier benchmark-only runtime revision (using an earlier persona tool-loop prompt rather than the neutral-persona profile behind Table~\ref{tab:main_results}'s 72.0\%; neither is tuned on FDB~v3 items). Panel~B measures standalone per-module footprints (not additive to Panel~A), while end-to-end replay uses the current full companion stack (\texttt{desk.yaml}, 124.7 unoptimized $\rightarrow$ 115.4 optimized BF16 $\rightarrow$ 58.2\,GiB FP8). Compare rows within each panel only.}
\label{tab:app_quant}
\scriptsize
\setlength{\tabcolsep}{3.4pt}
\renewcommand{\arraystretch}{1.15}
\begin{tabularx}{\linewidth}{Yrrrrrr}
\toprule
\multicolumn{7}{l}{\cellcolor{panelbg}\textbf{Panel A \quad Controlled full-stack comparison on public benchmarks (Earlier Benchmark-Only Rev.)}} \\
\midrule
Stack configuration & \shortstack[r]{VRAM (GiB)\\Steady / peak} & \shortstack[r]{FDB~v1\\TOR / Lat $\downarrow$} & \shortstack[r]{FDB~v1.5\\Int.\,$\uparrow$ / BC\,$\uparrow$} & \shortstack[r]{FDB~v1.5\\Aside\,$\downarrow$ / BG\,$\downarrow$} & \shortstack[r]{FDB~v3\\P@1 / F1 $\uparrow$} & \shortstack[r]{BBA~v1.1\\(1k) $\uparrow$} \\
\midrule
Full BF16 (27B and ASR)\newline Dual FP32 TTS & 98.9 / 100.5 & \textbf{1.46\%} / 0.90\,s & 87.0 / 96.0\% & 13.0 / \textbf{7.0\%} & \textbf{65.0} / 93.9\% & \textbf{96.3\%} \\
\rowcolor{rowhl}FP8 + unified TTS\newline 27B FP8, KV FP8, ASR FP8 & 65.0 / 65.6\textsuperscript{a} & 2.92\% / \textbf{0.85\,s} & \textbf{88.0 / 98.0\%} & 11.0 / 8.0\% & \textbf{65.0 / 96.4\%} & 94.1\% \\
\rowcolor{rowhl}NVFP4 + unified TTS\newline 27B NVFP4, KV FP8, ASR FP8 & \textbf{58.0 / 58.7} & --\textsuperscript{b} & \textbf{88.0} / 96.0\% & \textbf{10.0 / 7.0\%} & 62.0 / 93.4\% & 95.3\% \\
\bottomrule
\end{tabularx}

\vspace{3pt}

\begin{tabularx}{\linewidth}{lrrlY}
\toprule
\multicolumn{5}{l}{\cellcolor{panelbg}\textbf{Panel B \quad Per-module precision and model-size ablations}} \\
\midrule
Module and precision & VRAM (weights) & Speed / Lat.\ & Local quality and fidelity & Takeaway \\
\midrule
LLM 27B BF16 (KV auto) & 58.9 / 62.0 (50.1) & 94.4\,tok/s & Addr 0.877 $\cdot$ Ovl \textbf{0.814} $\cdot$ EarFix 82.1\% & BF16 baseline \\
LLM 27B FP8 (KV FP8) & 36.8 / 38.9 (27.6) & 110.7\,tok/s & Addr \textbf{0.885} $\cdot$ Ovl \textbf{0.814} $\cdot$ EarFix 82.1\% & $-$37.5\% VRAM \\
\rowcolor{rowhl}LLM 27B \textbf{NVFP4} (KV FP8) & 26.8 / 29.9 (20.4) & \textbf{150.6\,tok/s} & Addr 0.883 $\cdot$ Ovl 0.797 $\cdot$ EarFix 82.1\% & $+$59.5\% tok/s \\
LLM 27B AWQ-INT4 (KV FP8) & 24.8 / 27.9 (18.3) & 127.1\,tok/s & Addr 0.876 $\cdot$ Ovl 0.801 $\cdot$ EarFix 82.1\% & $-$58\% VRAM \\
LLM 4B FP8 (KV FP8) & 9.9 / 11.4 (4.3) & 348.3\,tok/s & Addr 0.792 $\cdot$ Ovl 0.577 $\cdot$ EarFix 66.7\% & Local 32\,GB tier \\
\midrule
ASR 1.7B BF16 (4G$\to$512M) & 11.3\,$\rightarrow$\,7.6 & 48.2\,$\rightarrow$\,47.3\,ms & JA 3.54\% $\cdot$ ZH 2.02\% $\cdot$ EN $\Delta$ 0.00\% & Lossless KV cap \\
\rowcolor{rowhl}ASR 1.7B \textbf{FP8} & \textbf{6.5 / 6.2}\textsuperscript{c} & 50.3 / 47.7\,ms\textsuperscript{c} & JA 3.54/3.45\% $\cdot$ ZH 2.02\% $\cdot$ EN $\Delta$ $\le$0.52\% & $-$42\% vs.\ raw \\
ASR 0.6B BF16 & 5.3 / 8.1 & 45.3\,ms & JA 3.58\% $\cdot$ ZH 2.20\% $\cdot$ EN $\Delta$ 3.54\% & Higher EN WER \\
\midrule
TTS Dual FP32 (raw $\to$ opt) & 54.2\,$\rightarrow$\,49.3 & 91.7\,$\rightarrow$\,91.9\,ms & JA 3.02\% $\cdot$ UTMOS 2.813 $\cdot$ Whisp.\ \textbf{0.79\%} & Bit-identical \\
TTS Merged BF16 \textit{(ablation)} & 13.9 / 15.7 & 62.2\,ms & UTMOS 2.756 $\cdot$ $\rho$ 0.68 $\cdot$ Whisp.\ 3.17\% & 4\texttimes{} whisper CER \\
\rowcolor{rowhl}TTS \textbf{Unified BF16+FP32 LoRA} & \textbf{14.5 / 16.3} & 98.4\,ms & JA 2.92\% $\cdot$ UTMOS \textbf{2.829} $\cdot$ Whisp.\ \textbf{0.79\%} & $-$73.2\% VRAM \\
\bottomrule
\end{tabularx}
\par\smallskip\noindent\scriptsize\raggedright
\textbf{Panel A.} FP8 scores 96.4\% Tool~F1 on FDB~v3, while its BBA difference (94.1\% vs.\ 95.3\% for NVFP4) is concentrated in \texttt{formal\_fallacies}, where NVFP4 scores 4.4\,pp higher than FP8. Both quantized stacks use unified BF16+FP32 LoRA TTS and record 0.0\% false backchannel stops. FDB~v1.5 uses \texttt{C\_RESPOND} for interruptions, asides, and background speech, and \texttt{C\_RESUME} for backchannels.\\
\textsuperscript{a}The separate end-to-end FP8 run with VoxTurn measured 58.2 / 60.4\,GiB. \textsuperscript{b}FDB~v1 was not run for NVFP4.\\
\textbf{Panel B.} NVML columns list steady and peak GiB, with arrows showing before-and-after changes. \textsuperscript{c}FP8 ASR entries give per-channel / per-tensor steady VRAM, latency, and JA CER, and EN $\Delta$ reports the change in WER. Addr (AUC) and Ovl (Macro-F1) evaluate addressee and overlap classification. Local EarFix accuracy reaches 82.1\% with 27B and 66.7\% with 4B, while the separate 200-utterance lexicon test yields 80.0\% (Table~\ref{tab:app_targeted}). TTS rows report median TTFA and whisper CER, and $\rho$ measures intensity monotonicity (0.85 unmerged). Bold marks recommended variants as well as peak 27B throughput or quality.\par
\end{table}

\paragraph{End-to-end replay.}
Table~\ref{tab:deploy_tiers} maps B300 NVML footprints onto consumer and workstation capacities. In a single-GPU, 12-clip live WebSocket replay with zero errors, steady/peak VRAM was 28.21/30.69\,GiB for local 4B FP8 (570.7\,ms p50 first audio), 43.09/46.08\,GiB for 27B AWQ, 58.20/60.36\,GiB for 27B FP8 with unified TTS, and 115.35/118.19\,GiB for optimized BF16 (vs.\ 124.7/125.8\,GiB unoptimized).

\paragraph{Lossless serving.}
Sequential startup separates worker peaks, and request coalescing with the 512\,MiB ASR KV cap preserves recognition quality. Short-circuiting empty stores cuts embedding requests from 200 to 0, and maximum turn-loop lag falls by 96.3\% (27.1 to 1.0\,ms). On the compact precision probe (Table~\ref{tab:app_quant}), unified BF16+FP32 LoRA TTS achieves 98.4\,ms median time to first audio (TTFA) vs.\ 91.9\,ms for dual FP32, both with 0.00\% ZH/EN error (Table~\ref{tab:alice_tts} reports full Seed-TTS-Eval error). Preloading references (\texttt{--warm-refs-from-config}) cuts first-turn English chunk latency from 2,562\,ms to 72.9\,ms.

\paragraph{Device placement.}
In two-GPU setups, GPU~0 (Blackwell) runs NVFP4 dialogue (26.8/29.9\,GiB), and a 32\,GB GPU~1 hosts audio workers with VoxTurn ($\sim$23.6\,GiB steady, $\sim$25.5\,GiB peak). Using CPU Smart~Turn lowers GPU~1 to $\sim$19.3--21\,GiB steady ($\sim$23\,GiB peak), which fits two RTX~5090s (VoxTurn) or an RTX~5090 plus a 24\,GB RTX~4090 (Smart~Turn). One 32\,GB card fits the audio stack alone or with local 4B dialogue.

\end{document}